\documentclass[aps,physrev,reprint,superscriptaddress,longbibliography,floatfix]{revtex4-2}
\usepackage{amsmath,amssymb,graphicx,bm,xcolor}
\usepackage[colorlinks=true,citecolor=blue,linkcolor=blue,urlcolor=blue]{hyperref}
\newcommand{\Tr}{\mathrm{Tr}}
\newcommand{\Var}{\mathrm{Var}}
\newcommand{\FQ}{F_Q}
\newcommand{\FC}{F_C}
\newcommand{\FSQL}{F_{\rm SQL}}
\newcommand{\ee}{\mathrm{e}}
\newcommand{\ii}{\mathrm{i}}

\begin{document}

\title{Displacement sensing beyond one lattice period with finite-energy grid states}

\author{S.~Abdullah}
\email{shirwan.abdullah@kissr.edu.krd}
\affiliation{Kurdistan Institution for Strategic Studies and Scientific Research, Sulaymaniyah, Kurdistan Region, Iraq}

\date{\today}

\begin{abstract}
A grid state of an oscillator can measure a small displacement beyond the standard quantum limit in either quadrature, but its peaks repeat, so the usual readout cannot tell apart displacements one lattice period apart. A sensor that covers several periods must locate the displacement within a cell and also identify the cell. We show that repeated homodyne readings of a finite-energy grid state do both: the narrow peaks give the position within a cell, and the shift of their envelope gives the cell. For the grid states studied, sharper peaks come with a broader envelope, so a more sensitive state needs more readings to fix the cell. We simulate a mechanical resonator at its intrinsic loss rate, read by an ideal complete optical state swap, with the same displacement, drawn uniformly over $\pm6.6$ lattice periods, applied before each readout. With about $5.5$~ms per quadrature, changing the preparation lowers the mean-squared error four- to fivefold relative to optimal processing of $44$ identical grid preparations. Both routes, using a few ground-state readings or rotating half of the grid preparations, bring the error below the lower bound for position measurements on those $44$ independently prepared copies. With twice as many readings of one quadrature the grid alone suffices, with a total error $7\%$ above the local Cram\'er--Rao value. At equal time the sensor carries $2.5$ to $4.1$ times the Fisher information of a vacuum probe, depending on where the readout loses energy.
\end{abstract}

\maketitle

\section{Introduction}
\label{sec:intro}

Grid states, the Gottesman--Kitaev--Preskill (GKP) code states of a bosonic mode \cite{GKP2001}, concentrate the position wave function of an oscillator into a comb of narrow peaks. A displacement $\delta$ shifts the comb as a whole, so the peaks estimate $\delta$ with a quantum Fisher information that grows linearly with the mean occupation, in either quadrature \cite{Duivenvoorden2017}. Grid states have been prepared and stabilized in trapped ions and superconducting circuits \cite{Fluhmann2019,CampagneIbarcq2020,deNeeve2022,Sivak2023} (see Refs.~\cite{TerhalReview2020,GrimsmoPuri2021} for reviews). They have been used to sense below the standard quantum limit in both quadratures \cite{Valahu2025}, and the estimation theory of a continuously stabilized grid sensor has been worked out \cite{Labarca2026}. Encodings that sense a force while storing a qubit have also been proposed \cite{Bai2026}.

The price of this sensitivity is range. The usual readout of a grid state is modular: phase estimation of the lattice displacement operators through an ancilla returns $\delta \bmod L$, where $L$ is the lattice period, so the result is unique only for $|\delta| < L/2$ \cite{Duivenvoorden2017}. Analyses of grid sensors therefore assume that the displacement is known beforehand to within a fraction of a cell \cite{Labarca2026}. For a broad Gaussian prior, an ideal grid probe no longer outperforms a coherent state in the protocol of Ref.~\cite{Hanamura2021}, and a recent comparison of displacement sensors names the limited dynamic range as the drawback of the GKP protocol \cite{Prabhu2026}. The analog information used in GKP error correction \cite{Fukui2017} refines the position within a cell; once the record is folded onto one period, as in that use, it carries no information about the cell.

A sensor that must cover several periods thus faces two questions: how precisely is the displacement located within a cell, and how reliably is the cell identified? Both draw on the same time, because every reading of a stabilized grid is followed by an interval in which the grid is rebuilt. Existing routes to a larger range answer the second question with an added resource. Entangling the oscillator with a qudit enlarges the unit cell \cite{Chakraborty2026}, and ancilla measurements interleaved with the signal reduce the phase ambiguity \cite{Mentesoglu2026}.

What has not been explored is a property of every grid state that can be prepared. A physical grid state has finite energy, so its comb sits under an envelope of variance $\Var(\hat q)$, and the envelope moves with the signal. Homodyne readings of $\hat q$ therefore carry the full displacement, and not only its value within a cell: their average locates the envelope and hence the cell, while the comb gives the position within the cell. We call this \emph{self-unwrapping}, since the record removes the modular ambiguity, i.e., it unwraps the phase $2\pi\delta/L$ of the comb, with no second probe and no auxiliary measurement. Likelihoods of homodyne records of finite-energy grid states have been studied for decoding a logical qubit, with the displacement treated as a nuisance \cite{Wakaura2026}; here the displacement is the quantity of interest.

We ask how a fixed measurement time is best spent on the two questions, for a gigahertz mechanical resonator at its intrinsic loss rate, read by an optical state swap, with the same displacement applied before each readout. The central result is a comparison at fixed time (Sec.~\ref{sec:zzb}). In about $5.5$~ms, the time that a block shared between the two quadratures leaves to each, $44$ readings of identically prepared grids fit. Neither optimal processing of them nor any other measurement of position on these copies reaches the error that a changed preparation achieves. Replacing three grid readings by four shorter readings that start from the ground state left by an ideal swap, or rotating the grid for half of the readings, brings the error below the bound for copies of the original grid. Better processing of the same readings gains a quarter, whereas changing the preparation gains a factor of four to five.

The reason is a limit of the envelope (Sec.~\ref{sec:law}). For a pure probe that is symmetric between its quadratures, the variance of the envelope is a quarter of the quantum Fisher information, and for a mixed one that is a lower bound on the variance. A design estimate based on the sample mean therefore requires more readings for sharper grids in the family studied. A test between adjacent cells gives a necessary condition close to this estimate: if the minimum error for discriminating two displacements one period apart exceeds the error target, no measurement of position on independently prepared copies identifies the cell within that target. A Ziv--Zakai bound turns the same argument into a limit on the total error. Where enough readings fit, the grid's own pattern suffices, and the grid is best rebuilt only in part between readings (Sec.~\ref{sec:decoder}). Section~\ref{sec:ground} treats the coarse readings, and Sec.~\ref{sec:sensitivity} the device requirements and the sensitivity in physical units.

We claim no priority on grid-state sensing, on its estimation theory, or on the finite-energy envelope, all of which are established \cite{GKP2001,Duivenvoorden2017,Labarca2026,Valahu2025}; combining a fine probe with a coarse one that has no ambiguity is likewise a standard strategy of phase estimation \cite{Higgins2007}. Nor do we claim that a grid state is the best probe for a signal that recurs before every reading: a squeezed vacuum of the same occupation is more sensitive in one quadrature (Sec.~\ref{sec:sx}). What is new is the use of the envelope in the homodyne record, the limit and the error bound that follow from it for measurements of position, and the division of a block between grid readings and ground-state readings. We derive the readout bounds and evaluate them numerically for a simulated resonator. Two device requirements, the readout efficiency and the frequency stability of the oscillator, lie beyond present devices of the class we consider.

\section{Model}
\label{sec:system}

\subsection{Sensor and loss}

We consider one bosonic mode with quadratures $\hat q = (\hat a + \hat a^\dagger)/\sqrt2$ and $\hat p$, so that the vacuum variance is $\tfrac12$. A pure finite-energy grid state is obtained by applying the envelope operator $\ee^{-\Delta^2\hat a^\dagger\hat a}$ to the ideal grid state \cite{RSG2020}. The envelope parameter $\Delta$ sets the width of the peaks and, through $\Var(\hat q) \approx 1/(2\Delta^2)$, the width of the envelope. We use the square lattice of period $L = \sqrt{2\pi}$ in both quadratures, which carries no logical qubit and is the natural one for sensing \cite{Duivenvoorden2017}, and hold the grid at $\Delta = 0.30$ with the two-dissipator stabilizer of such states \cite{RSG2020,Sellem2026}.

As a platform we take the mechanical mode of a phononic-crystal resonator, with $\omega_m/2\pi = 5~\mathrm{GHz}$, $Q_m = 2.5\times10^8$, and $T = 10~\mathrm{mK}$ \cite{MacCabe2020,Wallucks2020,Riedinger2018}. Its quadrature is read by a state swap: an optical pulse on the red sideband transfers the mechanical state to the light \cite{Hofer2011,Riedinger2018,Wallucks2020}, which is measured by homodyne detection with a total efficiency $\eta = 0.95$ [Fig.~\ref{fig:platform}(a)]. This efficiency is a target; the transfer efficiency reported for this device class is $14\%$, limited by absorption heating \cite{Wallucks2020}. We assume that the stabilizing reservoir can be engineered on this mode at a rate $\gamma_{\rm eng}/2\pi = 20~\mathrm{kHz}$. Engineered reservoirs have stabilized squeezed states of mechanical motion \cite{Kronwald2013,Wollman2015}, and heralded protocols that prepare grid states through a coupling of radiation-pressure form have been proposed for the motion of a trapped ion \cite{Pirandola2006} and for a mechanical resonator \cite{Ghosh2026}. A reservoir that stabilizes a grid state has not been demonstrated on a mechanical mode, and we do not address how to build one.

Throughout the measurement cycle the mode loses energy at its intrinsic rate $\gamma_m = \omega_m/Q_m = 126~\mathrm{s^{-1}}$, i.e., $\gamma_m/\gamma_{\rm eng} = 1.0\times10^{-3}$, and all results for the device use this rate. To show what changes if the reservoir drives add loss, Appendix~\ref{app:state} repeats the main results with a loss rate about twenty times larger during the stabilization; we call this the high-loss comparison.

\subsection{Signal and estimation conventions}

The signal is a classical displacement $\delta$ of $\hat q$, generated by $\hat p$. We take it to be produced by a resonant drive pulse of unknown amplitude, phase-locked to the frame of the reservoir and applied in a slot of $1~\mu\mathrm{s}$ while the stabilization is off, immediately before each readout. The slot duration is an assumption of the model and is charged to every schedule we compare. The same $\delta$ acts in every window of a block. A force that acts throughout the cycle is a different signal (Sec.~\ref{sec:sx}), and a signal confined to a single window lies outside the scope (Sec.~\ref{sec:two-axis}).

We use the quantum Fisher information $\FQ$ defined through the symmetric logarithmic derivative. Its vacuum value, $\FSQL = 4\Var(\hat p)_{\rm vac} = 2$, defines the standard quantum limit \cite{Degen2017,Pezze2018}, and we call $\FQ/\FSQL$ the quantum gain. Next to $\FQ$ we report the classical Fisher information $\FC$ of the actual readout; Cram\'er--Rao values refer to locally unbiased estimators. Mean-squared errors of $\delta$ are quoted in units of $10^{-3}$, as in the tables and figures; where they are averaged over the displacement, it is drawn uniformly over $\pm6.6L$. A decoder makes a cell error when its estimate lies half a period or more from the true displacement, with probability $P_{\rm cell}(\delta) = \Pr_\delta(|\hat\delta - \delta| \ge L/2)$; for the continuous estimators of this paper the boundary itself has probability zero. Unless stated otherwise, all windows read the same quadrature.

\subsection{Measurement windows and record noise}
\label{sec:timing}

\begin{figure*}[t]
\includegraphics[width=\textwidth]{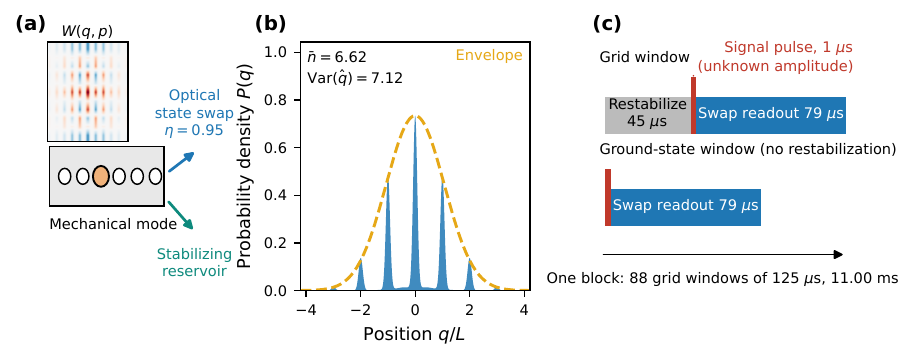}
\caption{Sensor and measurement sequence. (a) A mechanical mode held in a grid state by a stabilizing reservoir and read by an optical state swap followed by homodyne detection; the inset is the Wigner function of the simulated operating state. (b) Position marginal of the operating state (filled) and a Gaussian of the same variance (dashed), with $L=\sqrt{2\pi}$. (c) A grid window: restabilization, the signal pulse of unknown amplitude (drawn three times wider than to scale), and the readout. In a ground-state window the stabilization is left off, so that the mode starts from what the previous swap left in it.}
\label{fig:platform}
\end{figure*}

A grid window lasts $125~\mu\mathrm{s}$ and has three parts [Fig.~\ref{fig:platform}(c)]. For $45~\mu\mathrm{s}$ the reservoir rebuilds the grid from what the previous readout left in the mode. The stabilization is then switched off, the signal pulse acts for $1~\mu\mathrm{s}$, and the swap pulse reads $\hat q$ for $79~\mu\mathrm{s}$. We call the outcome a reading, and the list of outcomes of a block the homodyne record. One block consists of $\nu = 88$ grid windows and lasts $T_{\rm block} = 11.00~\mathrm{ms}$. Section~\ref{sec:scan} compares this restabilization time with others at the same total time. A window before which the stabilization is left off lasts $80~\mu\mathrm{s}$; it is used in Sec.~\ref{sec:ground}.

The sensor state is the state at the start of a readout once this cycle repeats, computed in a truncated Fock space for a swap that is effectively complete (Appendix~\ref{app:state}). We call it the operating state, $\sigma_{\rm op}$. Its moments are
\begin{equation}
\begin{gathered}
  \bar n = 6.62,\quad \Var(\hat q) = 7.12,\quad \langle \cos L\hat q\rangle = 0.835 ,
\end{gathered}
\label{eq:card}
\end{equation}
and its quantum Fisher information for a displacement is $\FQ = 26.8$ per quadrature, a quantum gain of $13.4$. After $45~\mu\mathrm{s}$ the grid is not fully rebuilt: one reading carries $89\%$ of the Fisher information reached after a long restabilization. Figure~\ref{fig:platform}(b) shows the position marginal, a comb of peaks of spacing $L$ under an envelope of variance $\Var(\hat q)$.

Let $P(x)$ be the position marginal of $\sigma_{\rm op}$. A reading is distributed as $P_{\rm rec} = P * \mathcal N(0,\sigma_{\rm rec}^2)$. The record noise $\sigma_{\rm rec}^2 = (1-\eta)/2\eta + \sigma_{\rm diff}^2$ collects the readout inefficiency referred to the input, $(1-\eta)/2\eta = 0.026$, and the diffusion during the readout, $\sigma_{\rm diff}^2 = 8.7\times10^{-3}$ (Sec.~\ref{sec:noise-budget}). The inefficiency may lie in the optical path after a complete swap, or in the swap itself, which then leaves $5\%$ of the energy in the mode. The record noise is the same in both cases, and we treat them as two limits, the complete swap and the $95\%$ swap; their operating states differ by less than $1\%$ in moments and Fisher informations (Appendix~\ref{app:state}). With this record noise a reading carries
\begin{equation}
  \FC^{\rm op} = 11.85 \quad (\eta = 0.95),
\end{equation}
which we call the operational Fisher information. It is $44\%$ of $\FQ$; we return to this gap in Sec.~\ref{sec:sx}.

The readings of a block are treated as independent. For a complete swap the mode is left in its ground state whatever the outcome, and they are. For the $95\%$ swap the state left in the mode depends on the outcome and on the signal; a simulation that keeps this dependence changes the total error of the decoder by less than $1\%$ (Appendix~\ref{app:state}).

\section{Reading a grid sensor at fixed time}
\label{sec:decoder}

\subsection{The homodyne record fixes the cell}

A displacement $\delta$ shifts the whole record density, so reading $i$ returns an outcome $m_i$ drawn from $P_{\rm rec}(\,\cdot - \delta)$. The log-likelihood of a trial displacement $d$,
\begin{equation}
  \ell(d) \;=\; \sum_{i=1}^{\nu} \log P_{\rm rec}(m_i - d)
  \label{eq:loglik}
\end{equation}
is not periodic in $d$. Its local maxima lie one period apart, but their heights follow the overlap of the envelope with the data, and the highest one marks the cell [Fig.~\ref{fig:decoder}(a)].

The simplest estimator makes the mechanism clear. The sample mean $\bar m$ of the outcomes estimates $\delta$ with variance $\sigma_{\bar m}^2 = [\Var(\hat q) + \sigma_{\rm rec}^2]/\nu$, so, treated as Gaussian, it falls in the wrong cell with probability $2Q[(L/2)/\sigma_{\bar m}]$, where $Q$ is the Gaussian tail function. For one block this probability is $1.1\times10^{-5}$. All readings remain available for the estimate within the cell.

To judge such a number we need a tolerance. We fix a target cell-error probability $\varepsilon = 6.35\times10^{-4}$, i.e., $2Q(z) = \varepsilon$ with $z = 3.42$, and call it the cell-error budget. It is a design choice and not a property of the sensor; the frontier of Sec.~\ref{sec:law} depends on it only through $z$, which changes from $3.3$ to $3.9$ as $\varepsilon$ goes from $10^{-3}$ to $10^{-4}$. The sample mean meets this budget with a wide margin. Its cell error is about $2.4$ times a lower bound for any processing of the record, the minimum error for discriminating two displacements one period apart (Appendix~\ref{app:bounds}).

\subsection{Maximum-likelihood decoder}

We maximize Eq.~\eqref{eq:loglik} in two stages and call the result the full-record decoder. The first stage finds the displacement within a cell from the record folded onto one period. The second compares the full likelihood at that position in seven adjacent cells and refines the estimate in the best one. Both use the tabulated record density of the simulated state, with no parametric model of the comb (Appendix~\ref{app:decoder}). For one block of the operating state the cell-error probability of this decoder is
\begin{equation}
  P_{\rm cell} = 1.0~(0.7\text{--}1.3)\times10^{-5},
\end{equation}
($95\%$ interval in parentheses; Appendix~\ref{app:decoder}), a factor $2.2$ above this lower bound. The total error, i.e., the mean-squared error with the wrong-cell decisions included, is $1.02$, against the Cram\'er--Rao value $1/(\nu\FC^{\rm op}) = 0.96$. The cell-error part $P_{\rm cell}L^2$ accounts for the excess; within the correct cell the error agrees with the Cram\'er--Rao value at the precision of the simulation.

Because the record density shifts rigidly with $\delta$ and the decoder searches the cells about the sample mean, both errors are independent of the displacement within the model, which we tested up to $\delta = 6.6L$. Our statements about range are limited to this span. Within it the range is set not by the lattice but by the calibration and the dynamic range of the receiver, and by the drive that the signal pulse requires (Sec.~\ref{sec:noise-budget}).

\subsection{How long to rebuild the grid}
\label{sec:scan}

A longer restabilization gives a sharper grid and a more informative reading, but fewer readings fit into the block. To find the balance, we computed the window cycle for restabilization times between $30$ and $130~\mu\mathrm{s}$ and simulated the decoder for the number of readings that each allows in about $11$~ms (Table~\ref{tab:scan}).

\begin{table}[t]
\caption{Restabilization time $t_{\rm r}$ at fixed total time (about $11$~ms, one quadrature, complete swap). $\nu$ is the number of readings that fit, $\langle\cos L\hat q\rangle$ the contrast of the grid at the start of a readout, $\FC^{\rm op}$ the Fisher information of one reading, $\nu\FC^{\rm op}$ that of the block, and $P_{\rm cell}$ and MSE the cell-error probability and the mean-squared error of the full-record decoder (Monte Carlo; $95\%$ intervals and standard errors in the last digit in parentheses). The minimum error for discriminating adjacent cells is shown in Fig.~\ref{fig:decoder}(c).}
\label{tab:scan}
\begin{ruledtabular}
\footnotesize
\begin{tabular}{ccccccc}
$t_{\rm r}$ [$\mu$s] & $\nu$ & $\langle\cos L\hat q\rangle$ & $\FC^{\rm op}$ & $\nu\FC^{\rm op}$ & $P_{\rm cell}$ [$10^{-5}$] & MSE [$10^{-3}$] \\
\hline
$30$ & $100$ & $0.772$ & $10.0$ & $1001$ & $0.1~(0.003$--$0.6)$ & $1.013(7)$ \\
$45$ & $88$ & $0.835$ & $11.9$ & $1043$ & $1.0~(0.7$--$1.3)$ & $1.024(9)$ \\
$65$ & $76$ & $0.864$ & $12.9$ & $979$ & $5.9~(4.5$--$7.6)$ & $1.39(5)$ \\
$90$ & $64$ & $0.874$ & $13.2$ & $848$ & $20~(17$--$23)$ & $2.43(9)$ \\
$130$ & $52$ & $0.876$ & $13.3$ & $694$ & $82~(76$--$88)$ & $6.6(2)$ \\
\end{tabular}
\end{ruledtabular}
\end{table}

\begin{figure*}[t]
\includegraphics[width=\textwidth]{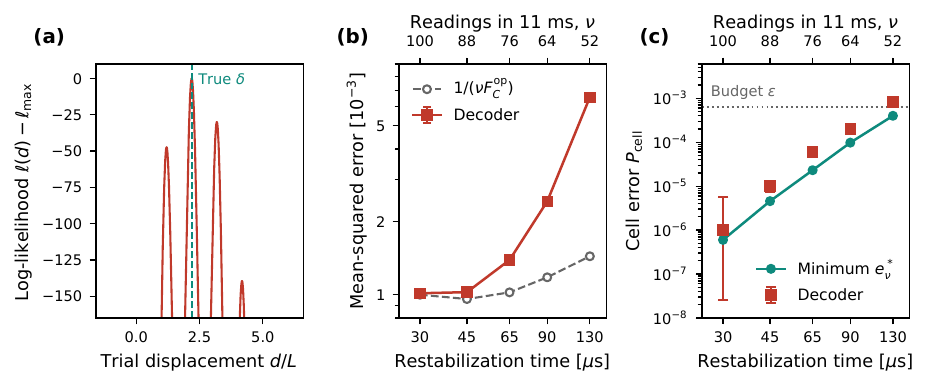}
\caption{Self-unwrapping and the choice of the restabilization time. (a) Log-likelihood of one simulated block of $88$ readings of the operating state for a true displacement $\delta = 2.2L$. The maxima lie one period apart and the envelope selects the correct one. (b) Mean-squared error of the full-record decoder against the restabilization time at a fixed total time of $11$~ms (squares), and the Cram\'er--Rao value of the record (circles); the upper axis gives the number of readings that fit. (c) Cell error for the same schedules: decoder (squares, with $95\%$ intervals) and minimum error for discriminating adjacent cells (circles). The dotted line is the budget $\varepsilon$.}
\label{fig:decoder}
\end{figure*}

The sharpest grid is not the most accurate sensor [Table~\ref{tab:scan} and Figs.~\ref{fig:decoder}(b) and \ref{fig:decoder}(c)]. After $130~\mu\mathrm{s}$ the grid is almost fully rebuilt, yet only $52$ readings fit: the block carries two thirds of the largest Fisher information, the cell error exceeds the budget, and the total error is more than six times the smallest one. The cell decision suffers most, because the envelope fixes the cell through the number of readings and gains nothing from sharper peaks. Of the five times tested, the Fisher information of the block is largest at $45~\mu\mathrm{s}$, which we take as the operating point; at $30~\mu\mathrm{s}$ the total error is the same within the statistical error. We keep the $65$-$\mu$s schedule as a second example, because coarse readings are worth more there (Sec.~\ref{sec:ground}).

\subsection{Two quadratures and single-window signals}
\label{sec:two-axis}

The homodyne receiver reads one quadrature per window, so alternating the quadrature within a block leaves $44$ readings for each. The decoder then assigns the wrong cell with probability $1.7\times10^{-3}$ per quadrature, more than twice the budget. Neither a better decoder nor a better measurement of position on these copies repairs this: at $\nu = 44$ the minimum adjacent-cell error exceeds $\varepsilon$ for the homodyne record and also for exact readings of the position (Sec.~\ref{sec:class}).

Both quadratures can be read within the budget in two ways. Whole blocks can alternate between the quadratures, at the cost of a factor $\sqrt2$ in sensitivity per quadrature and of a signal that must persist over two blocks. Or both quadratures share one block, in which a few grid windows of each are replaced by ground-state windows (Sec.~\ref{sec:both}). A displacement confined to a single window lies outside the scope of self-unwrapping: it contributes one outcome, and its cell cannot be fixed by averaging.

\begin{figure*}[t]
\includegraphics[width=\textwidth]{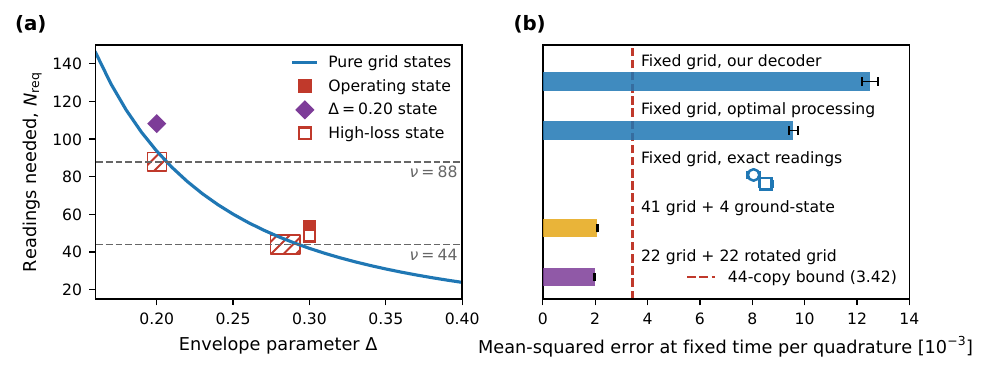}
\caption{Identifying the lattice cell at fixed measurement time. (a) Readings needed to identify the cell versus the envelope parameter $\Delta$ of pure grid states. The curve gives the sample-mean requirement. Symbols mark simulated states at the envelope parameter of their stabilizer, and dashed lines mark $88$ and $44$ readings. Hatched strips span the necessary binary-test threshold, which every decoder must pass, and the sample-mean design value (Secs.~\ref{sec:frontier-analytic}--\ref{sec:frontier}). (b) Mean-squared error in about $5.5$~ms per quadrature for a complete swap. The same displacement is applied before every readout and sampled uniformly over $\pm6.6L$ across blocks. The first three rows use $44$ identical grids. Open symbols give independent estimates for optimal processing of exact position readings. The last two rows use $41$ grid and four ground-state readings within the same time budget (ideal reset by the swap), or $22$ ordinary and $22$ rotated-grid readings ($45^\circ$, zero switching time assumed). The dashed line marks a conservative value of the Ziv--Zakai bound for position measurements on $44$ independently prepared copies of the original grid. Error bars are one standard error.}
\label{fig:frontier}
\end{figure*}

\section{Range--precision relation and its limit}
\label{sec:law}

\subsection{Envelope variance and quantum Fisher information}

Why should self-unwrapping ever fail? For a pure state the quantum Fisher information for a displacement of $\hat q$ is $\FQ = 4\Var(\hat p)$ \cite{Duivenvoorden2017}. If the probe is symmetric between its quadratures, $\Var(\hat p) = \Var(\hat q)$, and
\begin{equation}
  \FQ \cdot \frac{1}{\Var(\hat q)} = \FSQL^2 = 4 .
  \label{eq:law}
\end{equation}
The relation is elementary; its content lies in what the two factors mean here. $\FQ$ limits the rate at which the comb can deliver the estimate within a cell. $\Var(\hat q)^{-1}$ is the rate, per reading and before record noise, at which the mean of the record delivers the full displacement, and this is the resource that self-unwrapping consumes. A pure probe that senses both quadratures equally cannot raise the first without lowering the second by the same factor. A probe that favors one quadrature is not bound in this way: a squeezed state is sensitive in one quadrature and has no ambiguity in it.

For mixed states of the same symmetry Eq.~\eqref{eq:law} becomes the inequality $\FQ\,\Var(\hat q)^{-1} \le 4$, since $\FQ \le 4\Var(\hat p)$ for any state. For $\sigma_{\rm op}$ the product is $3.77$. Loss lowers it further, because it removes fine information faster than it narrows the envelope (Appendix~\ref{app:state}). For a mixed probe $\FQ/4$ is thus only a lower bound on the variance of the envelope.

\subsection{Limit of self-unwrapping}
\label{sec:frontier-analytic}

Consider a block of $\nu$ readings and the budget $\varepsilon$, with $z = Q^{-1}(\varepsilon/2)$. The cell is identified within the budget if the variance of the cell decision is below $(L/2z)^2$. Part of this variance is taken by the estimate within the cell, $\sigma_f^2 = 1/(\nu\FC^{\rm op})$, which leaves $\sigma_c^2 = (L/2z)^2 - \sigma_f^2$ for the mean of the record. Each reading contributes an information $[\Var(\hat q) + \sigma_{\rm rec}^2]^{-1}$ to this mean, so the number of readings required is
\begin{equation}
  N_{\rm req} = \frac{\Var(\hat q) + \sigma_{\rm rec}^2}{\sigma_c^2}
  \;\xrightarrow{\ \eqref{eq:law}\ }\;
  N_{\rm req} \approx \frac{\FQ/4 + \sigma_{\rm rec}^2}{\sigma_c^2} ,
  \label{eq:nreq}
\end{equation}
which for pure grids is linear in the quantum gain. Setting $N_{\rm req} = \nu$ gives the largest occupation at which the envelope fixes the cell,
\begin{equation}
  \bar n^* = \nu\,\sigma_c^2 - \sigma_{\rm rec}^2 - \tfrac12 ,
  \label{eq:frontier}
\end{equation}
where we used $\Var(\hat q) = \bar n + \tfrac12$ for a centered symmetric state. We call this occupation the frontier. For $\nu = 88$ and the budget above, $\bar n^* = 11.2$, which for pure grid states corresponds to $\Delta^* = 0.206$; for $\nu = 44$, $\bar n^* = 5.3$ and $\Delta^* = 0.294$. These expressions treat the cell decision as Gaussian, use the local variance $\sigma_f^2 \propto 1/\nu$ of the estimate within the cell, and neglect the covariance between that estimate and the mean of the record. They are a design rule, not a bound; Sec.~\ref{sec:class} gives a condition that every decoder must meet.

\subsection{Boundary for any decoder and any measurement of position}
\label{sec:class}

Equation~\eqref{eq:frontier} concerns the sample mean. A statement about every decoder follows from a binary test. A decoder that meets the budget at every displacement can be used to discriminate two displacements $\delta$ and $\delta + L$, by deciding for $\delta$ whenever its estimate lies less than half a period from $\delta$, with average error at most $\varepsilon$. Passing this test is necessary, not sufficient. Thus, if the minimum error $e^*_\nu$ of this discrimination, computed from the record densities shifted by $L$, exceeds $\varepsilon$, no decoder of the homodyne record meets the budget (Appendix~\ref{app:bounds}). For pure finite-energy grid states with the record noise of Sec.~\ref{sec:timing}, $e^*_{88}$ crosses $\varepsilon$ at $\Delta = 0.194$ and $e^*_{44}$ at $\Delta = 0.274$. Between these values and the sample-mean design values of Sec.~\ref{sec:frontier-analytic}, we have not determined whether an optimal decoder meets the budget.

The two boundaries are close because the peaks carry almost no information about the cell. A shift by exactly one period maps the comb onto itself, so for a comb under an envelope the peaks cancel from the likelihood ratio and only the envelope remains. Numerically, the Chernoff information of the two shifted record densities, i.e., the rate at which their discrimination error falls with the number of readings, exceeds that of a Gaussian of the same variance by at most $5.5\%$ for the states considered here (Appendix~\ref{app:bounds}). Maximum-likelihood processing thus gains little over the sample mean in the cell decision.

The same test bounds every measurement of position, and not only the homodyne receiver. The statement holds under four conditions: (i) the windows act on independently prepared copies of the same state; (ii) every window receives the same displacement; (iii) the effect of the complete record of a window is diagonal in $\hat q$ just after the displacement; and (iv) the number of windows $\nu$ is fixed. Condition (iii) concerns the whole record of a window and not each step separately: a step that rotates the state would let a later position measurement read $\hat p$. It admits homodyne detection with any efficiency, and ancilla rounds whose Kraus operators are functions of $\hat q$ at any wave number with no other dynamics between them, also when a later round is chosen from earlier outcomes.

Under these conditions the outcomes of a window can be generated from one exact reading of $\hat q$, distributed as $P(x - \delta)$, by a random map that does not depend on $\delta$, and such a map cannot lower the error of a discrimination (Appendix~\ref{app:bounds}). Hence, if the minimum error $e^{q}_\nu$ for discriminating $\delta$ from $\delta + L$ with $\nu$ exact readings exceeds $\varepsilon$, no readout that satisfies the four conditions meets the budget, with any decoder. For pure grid states the two thresholds, for exact readings and for the homodyne record, agree to three decimal places in $\Delta$, so the record noise of this receiver hardly moves the boundary. The statement covers the natural candidate for a second scale, a coarse modular measurement through an ancilla: no wave number, number of rounds, or adaptive choice of them brings the cell error below that of exact readings of the position on the same copies. The reason is that the realized position of a grid state lies near $\delta + jL$, where the cell index $j$ of the state itself fluctuates, and a fluctuation $j \to j+1$ produces exactly the same ancilla outcomes as a step $\delta \to \delta + L$ of the signal.

The conditions also mark what the statement does not cover. It concerns measurements of position: for an unrestricted joint measurement of the $\nu$ copies, the quantum Chernoff bound \cite{Audenaert2007} places the minimum error for two equally likely adjacent displacements below $\varepsilon$ in both examples of Sec.~\ref{sec:frontier}, so the test on adjacent cells does not exclude such a measurement (Appendix~\ref{app:bounds}). It concerns a fixed number of readings: where time permits, more readings of the same kind cross the boundary. And it concerns identical preparations that receive the same displacement, the condition that we give up in Sec.~\ref{sec:ground}. A probe in which the oscillator is entangled with a qudit before the signal acts \cite{Chakraborty2026} changes the lattice itself and also lies outside the statement.

\subsection{Where the limit applies}
\label{sec:frontier}

Figure~\ref{fig:frontier}(a) shows the number of readings that the sample mean requires, against the envelope parameter of pure grid states, together with the boundaries for $88$ and $44$ readings. Two simulated cases lie beyond them. The first is the operating state with the block shared between the quadratures: it requires $N_{\rm req} = 54$ readings and has $44$ per quadrature. The second is a sharper grid: at the drive strength of the operating state, the stabilizer set to $\Delta = 0.20$ holds a state with nearly twice the quantum Fisher information (Appendix~\ref{app:state}), which requires $108$ readings and has $88$. In both cases the minimum adjacent-cell error lies above $\varepsilon$, for the homodyne record and for exact readings alike (Appendix~\ref{app:bounds}). One quadrature of the operating state, with $88$ readings against the $54$ required, lies well inside.

\subsection{A bound on the total error}
\label{sec:zzb}

The boundaries above rest on a chosen cell-error target. A bound on the total error, with the wrong-cell decisions included, needs no such choice. For a displacement distributed uniformly over a span $W$, the Ziv--Zakai bound \cite{ZivZakai1969,Bell1997} reads
\begin{equation}
  \mathrm{MSE} \ge \int_0^W h\,\mathcal V\!\left[\Big(1 - \frac{h}{W}\Big)P_{\min}(h)\right] dh ,
  \label{eq:zzb}
\end{equation}
where $P_{\min}(h)$ is the minimum error for discriminating $\delta$ from $\delta + h$ with equal priors from the data of one block, and $\mathcal V f(h) = \max_{h' \ge h} f(h')$ fills the valleys of $f$. For a Gaussian probe the bound approaches the Cram\'er--Rao value as the span widens. For a grid state $P_{\min}(h)$ falls as $h$ grows from zero and rises again near $h = L$. Valley filling carries the value at this second maximum to all smaller $h$, so the cell ambiguity enters the integral with the weight $h$. We evaluate $P_{\min}(h)$ numerically from the distribution of the likelihood ratio, for the span $\pm6.6L$ ($W = 13.2L$), and quote conservative lower sums of the integral (Appendix~\ref{app:bounds}).

For $88$ homodyne readings the bound is $0.96$, the same as the local Cram\'er--Rao value to two digits, and the total error of the decoder lies about $7\%$ above it. For $44$ readings the bound, $4.55$, is $2.4$ times the local Cram\'er--Rao value, and our decoder reaches $12.5$ [Fig.~\ref{fig:frontier}(b)]. This decoder chooses the most likely cell, which keeps wrong-cell decisions rare but does not minimize the squared error. The posterior mean, which does, reaches $9.6$; the remaining factor $2.1$ measures how loose the bound is for this readout.

With $P_{\min}$ computed for exact readings of position, the argument of Sec.~\ref{sec:class} turns Eq.~\eqref{eq:zzb} into a bound for every measurement of position on independently prepared copies of the original grid, $3.42$ for $44$ readings. The same argument gives the minimum itself. Every such measurement is a random function of exact readings, so none has a lower error than the posterior mean of $44$ exact readings, which two independent simulations place at $8.0$ and $8.5$; these are estimates of the minimum, not bounds.

Blocks that give up identical preparations go below it. With $41$ grid readings and $4$ ground-state readings, which fit within the time of $44$ grid readings, the total error is $2.08$ (Sec.~\ref{sec:both}). With $40 + 4$ readings, so that the displacement acts as often as in the grid block, the error is $2.13$. Rotating the grid for half of $44$ readings gives $1.98$ (Sec.~\ref{sec:rotated}). All three lie near a quarter of the minimum for exact position readings of the original grid. Figure~\ref{fig:frontier}(b) collects these values, apart from the $40 + 4$ control. A version of Eq.~\eqref{eq:zzb} for collective measurements exists \cite{Tsang2012}; for these states it is weaker than the bounds above.

\section{Coarse readings}
\label{sec:ground}

\subsection{Ground-state windows}

The limit of Sec.~\ref{sec:class} holds for identical preparations, and giving up that condition in a few windows lifts it. A state-swap readout does this at no extra cost. The swap leaves the mode in or near its ground state, so a window before which the stabilization is left off starts from that state; we call it a ground-state window. It lasts $80~\mu\mathrm{s}$ and frees the $45~\mu\mathrm{s}$ of a restabilization. A block then has $n_g$ grid windows and $n_0$ ground-state windows.

If the swap is complete, the reading of a ground-state window is Gaussian about $\delta$ with variance $s_0^2 = \tfrac12 + \sigma_{\rm rec}^2 = 0.535$. Unlike a modular measurement, it is referenced to the signal alone and has no cell ambiguity. For the cell decision it weighs as much as $[\Var(\hat q) + \sigma_{\rm rec}^2]/s_0^2 = 13$ grid readings, while it removes only one reading from the estimate within the cell. In terms of Eq.~\eqref{eq:law} the ground state is the opposite end of the same relation, with $\FQ = 2$ and $\Var(\hat q)^{-1} = 2$. The relation constrains each preparation separately and does not bind a block that mixes two.

For the $95\%$ swap the mode keeps a fraction $a = \sqrt{1-\eta} = 0.22$ of its amplitude, so the reading $z$ of a ground-state window also contains the grid position of the preceding window, just read with outcome $y$; the combination $z - ay$ is again Gaussian about $\delta$, with a variance close to $s_0^2$ (Appendix~\ref{app:ground}). A pulse that transfers nearly all of the state still leaves a small amplitude, which the same combination removes exactly; a decoder that ignored it would bias the reference. The results quoted for a complete swap assume an ideal reset.

\subsection{What the envelope still contributes}
\label{sec:mixed}

\begin{figure*}[t]
\includegraphics[width=\textwidth]{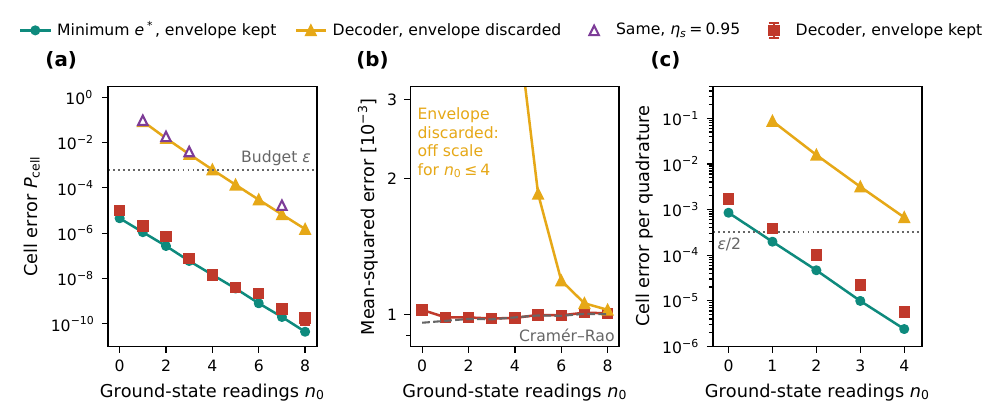}
\caption{Ground-state readings at the operating point. (a) Cell error of one block of about $11$~ms read in one quadrature, against the number $n_0$ of ground-state windows (schedules of Table~\ref{tab:mixed}). Circles: minimum error $e^*$ for discriminating adjacent cells with the envelope kept. Squares: simulated full decoder. Filled triangles: the same simulated readings decoded with the envelope discarded. Open triangles: the same for the $95\%$ swap, with the dependence between successive readings retained. (b) Mean-squared error for the same blocks, complete swap; the dashed line is the Cram\'er--Rao value. (c) Cell error per quadrature when the block is shared between the two quadratures (about $5.5$~ms per quadrature, with $44$ windows for the all-grid reference; complete swap). By the union bound, the error in either quadrature stays within the budget if each quadrature lies below $\varepsilon/2$ (dotted).}
\label{fig:ground}
\end{figure*}

Once coarse readings are in the block, the envelope might seem unnecessary: a conventional coarse--fine scheme would use the grid readings only modulo the period and let the coarse readings alone decide the cell. To separate the two contributions, we simulate blocks of $n_g + n_0$ windows that fit within the time of $88$ grid windows and decode the same readings twice: with the full likelihood, which keeps the envelope of the grid readings, and with the grid readings folded onto one period, which discards it (Table~\ref{tab:mixed} and Fig.~\ref{fig:ground}).

\begin{table*}[t]
\caption{Schedules within the same time budget at the operating point (one quadrature, about $11$~ms). $n_g$ and $n_0$ are the numbers of grid and of ground-state windows and $T$ is the duration. With the envelope kept, $e^*$ is the exact minimum error for discriminating adjacent cells and $P_{\rm cell}$ the cell-error probability of the simulated decoder; for $n_0 \ge 3$ these Monte Carlo values rest on few blocks with an ambiguous grid record and are order-of-magnitude estimates. With the envelope discarded the same readings are decoded with the grid readings folded onto one period. MSE is the mean-squared error with wrong-cell decisions included. For the $95\%$ swap the envelope-kept columns are for the decoder of Appendix~\ref{app:ground} ($5\times10^5$ blocks; upper limits at $95\%$ confidence), and the envelope-discarded columns for the simulation that retains the dependence between successive readings. The last row is a vacuum probe read for the same time.}
\label{tab:mixed}
\begin{ruledtabular}
\footnotesize
\begin{tabular}{llcccccc}
 & & & \multicolumn{3}{c}{Envelope kept} & \multicolumn{2}{c}{Envelope discarded} \\
Swap & $n_g + n_0$ & $T$ [ms] & $e^*$ & $P_{\rm cell}$ & MSE [$10^{-3}$] & $P_{\rm cell}$ & MSE [$10^{-3}$] \\
\hline
Complete & $88 + 0$ & $11.00$ & $4.6\times10^{-6}$ & $1.0~(0.7$--$1.3)\times10^{-5}$ & $1.024(9)$ & --- & --- \\
 & $87 + 1$ & $10.96$ & $1.1\times10^{-6}$ & $2.1(4)\times10^{-6}$ & $0.986(3)$ & $8.7\times10^{-2}$ & $545$ \\
 & $86 + 2$ & $10.91$ & $2.7\times10^{-7}$ & $7(1)\times10^{-7}$ & $0.985(1)$ & $1.6\times10^{-2}$ & $98$ \\
 & $86 + 3$ & $10.99$ & $5.9\times10^{-8}$ & $8(3)\times10^{-8}$ & $0.980(3)$ & $3.1\times10^{-3}$ & $20$ \\
 & $85 + 4$ & $10.95$ & $1.5\times10^{-8}$ & $1.4(3)\times10^{-8}$ & $0.983(3)$ & $6.4\times10^{-4}$ & $4.95$ \\
 & $84 + 5$ & $10.90$ & $3.6\times10^{-9}$ & $3.9(6)\times10^{-9}$ & $0.998(3)$ & $1.4\times10^{-4}$ & $1.85$ \\
 & $83 + 7$ & $10.94$ & $2.0\times10^{-10}$ & $4(1)\times10^{-10}$ & $1.009(3)$ & $6.7\times10^{-6}$ & $1.059(3)$ \\
 & $83 + 8$ & $11.02$ & $4.4\times10^{-11}$ & $2(1)\times10^{-10}$ & $1.006(3)$ & $1.5\times10^{-6}$ & $1.024(3)$ \\
$95\%$ & $88 + 0$ & $11.00$ & $4.4\times10^{-6}$ & $4~(0.5$--$14)\times10^{-6}$ & $1.00(2)$ & --- & --- \\
 & $87 + 1$ & $10.96$ & $6.2\times10^{-7}$ & $< 7\times10^{-6}$ & $0.968(2)$ & $9.6\times10^{-2}$ & $601$ \\
 & $86 + 2$ & $10.91$ & $8.9\times10^{-8}$ & $< 7\times10^{-6}$ & $0.967(2)$ & $1.9\times10^{-2}$ & $117$ \\
 & $86 + 3$ & $10.99$ & $1.1\times10^{-8}$ & $< 7\times10^{-6}$ & $0.948(2)$ & $4.0\times10^{-3}$ & $26$ \\
\hline
Vacuum probe & $0 + 137$ & $10.96$ & \multicolumn{2}{c}{no cell ambiguity} & \multicolumn{3}{c}{$3.90$ (complete swap), $2.39$ ($95\%$ swap)} \\
\end{tabular}
\end{ruledtabular}
\end{table*}

The envelope contributes substantially to the cell decision. With two ground-state windows in the block, the decoder that discards the envelope assigns the wrong cell in $1.6\%$ of the blocks, and its total error is a hundred times the Cram\'er--Rao value. The decoder that keeps the envelope, on the same readings, errs in fewer than one block in $10^{6}$. The $95\%$ swap behaves in the same way. Without the envelope, five ground-state windows are needed to meet the budget, and the total error is then still nearly twice that of the full decoder. The reason is the weight computed above: thirteen grid readings weigh as much as one coarse reading, so the envelope of the grid readings in these blocks is worth six to seven coarse readings, and it costs no time.

How much coarse readings are worth depends on how well the grid performs alone. At the operating point one to three ground-state windows lower the total error by only a few percent, mostly by removing the wrong-cell decisions; further ones raise it again because they displace grid readings. With the $65$-$\mu$s restabilization, where the grid alone leaves six times as many wrong cells, three ground-state windows lower the total error by $25\%$ (Appendix~\ref{app:ground}). For another state, schedule, or budget, the number of coarse readings can be chosen from the sample-mean expression of Sec.~\ref{sec:decoder} with the two kinds of reading weighted by their information, $\sigma_{\bar m}^{-2} = n_g/[\Var(\hat q) + \sigma_{\rm rec}^2] + n_0/s_0^2$; where the statistics are good, the resulting cell errors agree with the simulated decoder to within $15\%$. We have not optimized the placement of the ground-state windows within the block.

\subsection{A reference after every grid reading}
\label{sec:pairs}

With the $95\%$ swap, a ground-state window placed directly after a grid window does more than help to fix the cell. The combination $y + bw$ of Appendix~\ref{app:ground} removes most of the vacuum noise that the incomplete swap adds to the grid reading, lowering it from $0.026$ to $1.6\times10^{-3}$, and leaves the diffusion. Together with its reference, a grid reading paired in this way carries $1.5$ times the Fisher information per unit time of a grid reading alone (Appendix~\ref{app:ground}).

\begin{table}[t]
\caption{Blocks in which every grid window is followed directly by a ground-state window (pairs), against grid windows alone, at the operating point (one quadrature). The $5\%$ inefficiency of the readout is placed either in the swap, which leaves it in the oscillator, or in the optical detection after a complete swap. Pulses: number of times the displacement acts. Local: local information estimate, the inverse of the summed Fisher information of the readings, with the pairs transformed as in Appendix~\ref{app:ground}. Decoder: simulated mean-squared error with wrong-cell decisions included. For the pairs with the loss left in the oscillator, the two values are for $\delta = 0$ and $\delta = 6.6L$, each with a standard error of $0.004$ ($8\times10^4$ blocks each, retaining the dependence between successive readings; no wrong cell, one-sided $95\%$ upper limit $3.8\times10^{-5}$ each). The other decoder values are averages over the span (grid rows from Table~\ref{tab:mixed}; $1.2\times10^5$ blocks for the pairs). All errors in units of $10^{-3}$.}
\label{tab:pairs}
\begin{ruledtabular}
\footnotesize
\begin{tabular}{lcccccc}
 & & & \multicolumn{2}{c}{Loss in the oscillator} & \multicolumn{2}{c}{Loss in detection} \\
Schedule & Pulses & $T$ [ms] & Local & Decoder & Local & Decoder \\
\hline
$88$ grid & $88$ & $11.00$ & $0.967$ & $1.00(2)$ & $0.959$ & $1.024(9)$ \\
$53$ pairs & $106$ & $10.87$ & $0.653$ & $0.654$--$0.667$ & $1.375$ & $1.387(6)$ \\
$44$ pairs & $88$ & $9.02$ & $0.786$ & $0.789$--$0.808$ & $1.656$ & --- \\
\end{tabular}
\end{ruledtabular}
\end{table}

A block filled with $53$ such pairs has a total error a third below that of $88$ grid readings, with no wrong cell in any simulated block (Table~\ref{tab:pairs}). The gain does not come from the extra signal pulses: $44$ pairs, in which the displacement acts as often as in the grid block, still lower the error by a fifth.

The gain depends on where the inefficiency lies. If the swap is complete and the $5\%$ is lost in the optical detection, no later reading recovers it, the reference carries only its own information $1/s_0^2$, and the same $53$ pairs have a total error a third above that of the grid readings alone. A few ground-state windows still help in this case (Table~\ref{tab:mixed}); filling the block with them does not. Choosing the schedule therefore requires the efficiencies of the swap and of the optical detection to be calibrated separately. The two cases of Table~\ref{tab:pairs} are limits; we have not determined where the preferred schedule changes for a mixture of the two losses.

\subsection{A rotated grid}
\label{sec:rotated}

Identical preparations can also be given up with grid readings alone. The reservoir defines the orientation of the lattice in the frame of its drives (Sec.~\ref{sec:noise-budget}), so rotating that frame by $45^\circ$ prepares the same grid rotated in phase space; in our simulation the first reading after the change already carries the full Fisher information. Read along $\hat q$, the rotated grid has peaks of period $L/\sqrt2$, and a reading carries $5\%$ less Fisher information.

Two combs of periods $L$ and $L/\sqrt2$ line up only near shifts at which the two periods nearly coincide, which follow from rational approximations of $\sqrt2$ ($5L$, $7L$, $12L$), and the envelope separates those. In a short block the hardest binary separation among those tested is therefore no longer one period, and in the decoder simulations the cell error is more than fifty times smaller than for the same number of ordinary grid readings (Appendix~\ref{app:decoder}). With $44$ readings, half of them rotated, the decoder made no wrong decision in $1.2\times10^5$ blocks, and its total error, $1.98$, lies below the bound of Sec.~\ref{sec:zzb} for copies of the original grid. An error of $1^\circ$ in the angle lowers the Fisher information of a rotated reading by $3.4\%$, with no measurable change in the cell error. Where references are available they do better in short blocks, by about a factor of two (Appendix~\ref{app:decoder}); rotation is the route for grid readings alone.

\subsection{Blocks beyond the limit}
\label{sec:both}

Where the grid alone fails, coarse readings decide the outcome. With the block shared between the quadratures, $44$ grid windows per quadrature miss the budget for any measurement of position (Sec.~\ref{sec:frontier}). An error in either quadrature stays within the budget if the cell error of each is below $\varepsilon/2$. As Fig.~\ref{fig:ground}(c) shows, two ground-state windows per quadrature achieve this. With $41 + 4$ windows the total error per quadrature is $2.08$, against $7.9$ for a vacuum probe that reads each quadrature for the same time (Appendix~\ref{app:ground}). Per unit time, such blocks give each quadrature the same total error as alternating whole blocks to within $2\%$, while the signal needs to persist over one block instead of two. Here the four ground-state readings carry $57\%$ of the inverse-variance weight of the cell decision, and the envelope is still needed: discarding it raises the cell error to $6.7\times10^{-4}$ and the total error to $6.2$.

The sharper grid of Sec.~\ref{sec:frontier} behaves in the same way. Even $88$ readings of its settled state lie beyond the limit of Sec.~\ref{sec:class}, and the decoder errs in $0.15\%$ of the blocks, whereas a single ground-state window brings the cell error below the budget (Appendix~\ref{app:ground}). On this device the sharper grid brings no gain: a reading carries hardly more information than at the operating point, because the record noise exceeds the variance of its peaks, and the grid is rebuilt slowly, so that a block of $11$~ms carries less than half the Fisher information of the operating schedule (Appendix~\ref{app:state}). We use this state only to demonstrate the limit.

\section{Device requirements and sensitivity}
\label{sec:sensitivity}

\subsection{Record noise and receiver requirements}
\label{sec:noise-budget}

During the $79$-$\mu$s readout the mode suffers the intrinsic loss and heating by optical absorption, which we budget at $\dot n_{\rm abs} \le 63~\mathrm{s^{-1}}$, a design target motivated by the pulse-induced heating measured in this device class \cite{Meenehan2015}; the thermal occupation is negligible. The model represents the variance that the two add as an effective diffusion $\sigma_{\rm diff}^2 = 8.7\times10^{-3}$ per readout (Appendix~\ref{app:state}). Loss also attenuates the mean of the record, by about $0.1\%$ for the swap pulses of Appendix~\ref{app:sensitivity}, a known factor that belongs to the calibrated gain of the receiver. Table~\ref{tab:devicecard} collects the requirements of this section.

\begin{table*}[t]
\caption{Device requirements at the operating point for one block of about $11$~ms read in one quadrature. D: demonstrated in this device class; T: target; A: assumption of the model.}
\label{tab:devicecard}
\begin{ruledtabular}
\footnotesize
\renewcommand{\arraystretch}{1.0}
\begin{tabular}{p{0.36\linewidth}p{0.50\linewidth}c}
Requirement & Role & Status \\
\hline\noalign{\vskip 1.5pt}
$Q_m \ge 2.5\times10^8$ & Loss rate of $126~\mathrm{s^{-1}}$ throughout the cycle; $4.7\times10^{10}$ demonstrated \cite{MacCabe2020} & D \\ \noalign{\vskip 1.5pt}
No additional loss while the reservoir is driven & A settled state at $19.6$ times the intrinsic loss, read with $65~\mu$s restabilization, has $1.7$ times the mean-squared error of the operating schedule (Appendix~\ref{app:state}) & A \\ \noalign{\vskip 1.5pt}
Readout by state swap and homodyne detection with total efficiency $\eta = 0.95$ (swap rate $\Gamma/2\pi \ge 6~\mathrm{kHz}$), sideband-resolved ($\kappa_{\rm opt}\ll\omega_m$), calibrated gain and dynamic range over $\pm14$ cells & Gaussian record noise and $\FC^{\rm op}=11.9$; leaves the mode near its ground state. No gain over a vacuum probe below about $\eta = 0.67$, estimated (Sec.~\ref{sec:efficiency}). Reported transfer efficiency: $14\%$ \cite{Wallucks2020} & T \\ \noalign{\vskip 1.5pt}
Swap and optical detection efficiencies calibrated separately & Decide whether a reference after every grid reading lowers the total error by a third (loss left in the oscillator) or raises it by a third (loss in the detection) (Sec.~\ref{sec:pairs}) & T \\ \noalign{\vskip 1.5pt}
$\dot n_{\rm abs} \le 63~\mathrm{s^{-1}}$ with the swap pulse on & Diffusion part of $\sigma_{\rm rec}^2$ & T \\ \noalign{\vskip 1.5pt}
Offset of the receiver $|o| \le 0.10\,L$ ($1.2~\mathrm{fm}$) for the cell decision; residual common offset after calibration $\lesssim 0.004\,L$ ($0.05~\mathrm{fm}$) & Cell error $\le 2.2\times10^{-4}$ at $0.10\,L$; a common offset adds $o^2$ to the mean-squared error, $5\%$ of that of the $41 + 4$ block at $0.004\,L$ & T \\ \noalign{\vskip 1.5pt}
Static detuning between the oscillator and the drive frame $\le 108~\mathrm{Hz}$ ($2.2\times10^{-8}$) & Loss of the Fisher information of a reading below $3\%$. Equivalent quasi-static noise scale: $T_2^* \approx 2~\mathrm{ms}$ & T \\ \noalign{\vskip 1.5pt}
Phase of a signal along the measured quadrature relative to the drive frame stable to $0.1~\mathrm{rad}$ over the block; for a resonant force, drive--oscillator agreement within $1.45~\mathrm{Hz}$ ($2.9\times10^{-10}$) & Displacement constant over the block (mean signal lowered by $0.2\%$) & T \\ \noalign{\vskip 1.5pt}
Signal pulse confined to the $1$-$\mu$s slot; resonant force of $76~\mathrm{fN}$ (rms) per lattice period, $0.50~\mathrm{pN}$ for $6.6L$ & Sets the largest displacement covered; the slot duration is assumed & A \\ \noalign{\vskip 1.5pt}
Engineered dissipation $\gamma_{\rm eng}/2\pi = 20~\mathrm{kHz}$, recovery rate $\lambda_{\rm rec} = 0.49\,\gamma_{\rm eng}$ & Restabilization in $45~\mu$s & T \\ \noalign{\vskip 1.5pt}
\end{tabular}
\end{ruledtabular}
\end{table*}

Self-unwrapping relies on the position of the record on an absolute scale, so a slow offset of the receiver cannot be told apart from the signal. For a static offset $o$ of the envelope reference, the cell error of the sample mean becomes $P_{\rm cell}(o) = Q[(L/2 - o)/\sigma_{\bar m}] + Q[(L/2 + o)/\sigma_{\bar m}]$. The budget tolerates $|o| \le 0.13\,L$; we require $|o| \le 0.10\,L$. The cell decision is the lenient part. An offset common to all readings also shifts the estimate by $o$ and adds $o^2$ to the mean-squared error of an otherwise unbiased estimator, as in any displacement sensor; keeping this below $5\%$ of the error of the $41 + 4$ block requires $|o| \lesssim 0.004\,L$ after calibration.

The lattice must also stay aligned with the measured quadrature. The reservoir defines its orientation in the frame of its drives, and a frequency offset between the oscillator and that frame rotates the state while the stabilization is off. The cell decision hardly notices this, because the envelope has the same variance in every quadrature. The estimate within the cell is fragile, because the rotation mixes into each peak the conjugate quadrature, whose spread is that of the envelope.

With a fixed offset carried through the whole window cycle (Appendix~\ref{app:sensitivity}), the Fisher information of one reading falls by $3\%$ at an offset of $108~\mathrm{Hz}$ for the slower of the two swap pulses that we consider; fluctuating detuning, whose effect depends on its spectrum, is not modeled. As a scale, quasi-static Gaussian detuning of this width corresponds to a free-induction coherence time of about $2~\mathrm{ms}$, whereas this device class has shown $15$ to $130~\mu\mathrm{s}$ \cite{MacCabe2020,Wallucks2020}. The requirement thus lies one to two orders of magnitude beyond present devices and calls for active tracking of the mechanical frequency.

Two conditions apply to the signal (Table~\ref{tab:devicecard}). Its phase relative to the drive frame must be stable over the block, which for a force resonant with the oscillator requires the drive and the oscillator to agree to $2.9\times10^{-10}$; a signal with components in both quadratures requires the drive frame to track its direction. And the pulse must deliver the displacement within its slot, which for the largest displacement that we tested deposits $137$ quanta (Appendix~\ref{app:sensitivity}). We do not analyze whether an actuator provides this; a longer slot lowers the force in proportion and costs time in every schedule alike.

\subsection{Readout efficiency}
\label{sec:efficiency}

\begin{figure*}[t]
\includegraphics[width=\textwidth]{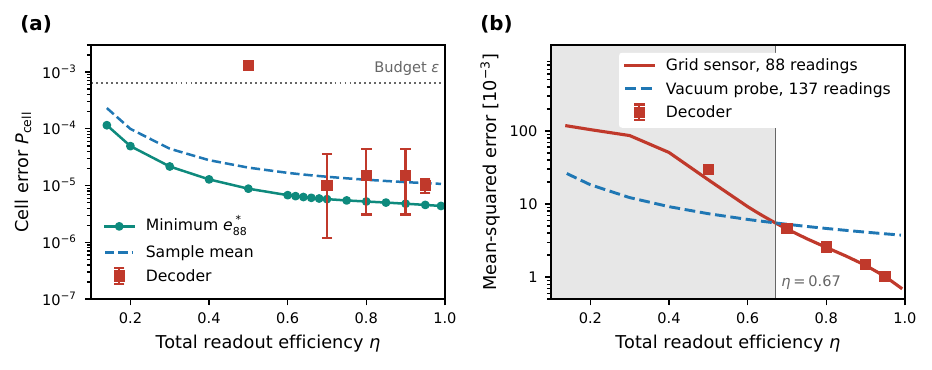}
\caption{Operating schedule ($88$ grid readings in $11$~ms, complete swap) against the total efficiency $\eta$ of the readout. (a) Cell error: minimum error for discriminating adjacent cells (circles), sample-mean value (dashed), and simulated decoder (squares, $95\%$ intervals). The dotted line is the budget $\varepsilon$. (b) Mean-squared error with wrong-cell decisions included: grid sensor (solid line, approximation by the Cram\'er--Rao value plus the estimated cell-error part; squares, simulated two-stage decoder, which fails at $\eta = 0.5$) and a vacuum probe read with the same efficiency for the same time (dashed). In the shaded region, $\eta < 0.67$, the vacuum probe has the lower error according to this approximation.}
\label{fig:efficiency}
\end{figure*}

The readout efficiency is the requirement furthest from present devices, and the two questions of this paper depend on it in opposite ways (Fig.~\ref{fig:efficiency}). Here the inefficiency is placed in the optical path after a complete swap. The cell decision tolerates a poor readout: it rests on the envelope, whose variance is far larger than the record noise, and the minimum adjacent-cell error of the operating schedule stays below the budget for every efficiency down to $0.14$, the reported transfer efficiency. The precision within the cell does not: the record noise washes out the peaks, and $\FC^{\rm op}$ falls from $11.9$ at $\eta = 0.95$ to $2.5$ at $0.70$.

Below about $\eta = 0.67$, an estimate from the approximation of Fig.~\ref{fig:efficiency}(b), a vacuum probe read with the same efficiency for the same time has the lower total error for a displacement applied once per window. The envelope still identifies the cell there, but the grid no longer pays for the time spent rebuilding it. The simulated decoder follows these estimates down to $\eta = 0.7$. At $\eta = 0.5$ the folded record no longer fixes the position within the cell reliably, and the two-stage decoder misses the budget. The sample mean still identifies the cell there, with a cell error of $2.1\times10^{-5}$, but gives up the position within it; a decoder that maximizes the likelihood jointly, which we have not implemented, may improve the total error.

\subsection{Sensitivity and reference probes}
\label{sec:sx}

With the zero-point amplitude of the $5$-GHz mode, the displacement sensitivity of one block read in one quadrature is $\approx 22~\mathrm{am}/\sqrt{\mathrm{Hz}}$, from the Cram\'er--Rao value of the record, for a displacement applied once per window before the swap pulse (Appendix~\ref{app:sensitivity}; one-sided spectral densities, with the bandwidth set by the duration of the block). Reading both quadratures, by alternating blocks or with four ground-state windows each in one block (Sec.~\ref{sec:both}), worsens this figure by $\sqrt2$ per quadrature.

For this signal the reference is a vacuum probe read by the same pulses. Per reading the grid sensor carries $6.3$ times its Fisher information, about half the quantum gain of the state. A vacuum probe needs no restabilization, so $137$ of its readings fit into one block, and at equal time the gain in Fisher information is $4.1$ for a complete swap and $2.5$ for the $95\%$ swap, where the amplitude left in the mode also carries signal. In total error, with the wrong-cell decisions of the grid sensor included, the ratio is $3.8$ for a complete swap (Table~\ref{tab:mixed}). A squeezed vacuum of the same occupation carries $1.6$ times the Fisher information of the grid state per reading in its squeezed quadrature and can serve the two quadratures in alternate readings. This is expected, since $\FQ \approx 4\bar n$ for a grid state and $8\bar n$ for squeezed vacuum \cite{Caves1981}. The case for a grid sensor is therefore never that it wins in a single quadrature; it is that the same preparation resolves small displacements in either quadrature, measured in separate readings.

A force that stays on is a different signal. While the swap pulse is on, the force is read with a weight that falls as the mode empties, and during the restabilization the reservoir holds the peaks on the lattice, so little of the accumulated displacement survives. With the force carried through the whole window cycle, the model predicts a sensitivity of one block to a resonant force of $\approx 3.9$ and $\approx 5.8~\mathrm{aN}/\sqrt{\mathrm{Hz}}$ for the two swap pulses of Appendix~\ref{app:sensitivity}, which are examples and not bounds. For this signal the grid sensor has no advantage: a vacuum probe read by the same $88$ pulses and left free between them collects $2.3$ to $2.5$ times the Fisher information, because nothing erases the displacement that accumulates between readings. Averaging beyond one block combines blocks incoherently.

One further comparison concerns the gap between $\FC^{\rm op}$ and $\FQ$. For estimating both displacements from the operating state, the Holevo bound \cite{Holevo2011,AFD2019} exceeds the bound from the symmetric logarithmic derivatives by only $0.14\%$, and homodyne detection in alternate readings lies a factor $4.5$ above it. The gap is thus a property of the readout and not a quantum limit (Appendix~\ref{app:holevo}).

\section{Discussion}
\label{sec:outlook}

Given a fixed time to measure a displacement across several lattice periods, we have asked when to rebuild the grid, when its own pattern is enough, and when to change the preparation. A partly rebuilt grid read more often is the more accurate sensor, and its own pattern is enough when the number of readings comfortably exceeds the design estimate of Eq.~\eqref{eq:nreq}. For the grids studied that estimate grows with the sensitivity: for a probe that senses both quadratures equally, the variance of the envelope is at least a quarter of the quantum Fisher information, with equality for a pure state. Where the minimum error for discriminating adjacent cells exceeds the target, as for $44$ readings of the operating state, no measurement of position on independently prepared copies meets it, a modular ancilla measurement included. A few readings that start from the ground state, which a state-swap readout provides at no extra cost, or a rotated grid do. The envelope of the grid readings should still be kept in the decoder: in the $41 + 4$ block, keeping it lowers the mean-squared error from $6.2$ to $2.08$. Whether to follow every grid reading with a ground-state reading depends on where the readout loses energy, which an experiment therefore has to measure.

These statements have limits. All results come from simulations of a model, and we have assumed, not shown, that the stabilizing reservoir can be engineered on a mechanical mode and that driving it adds no loss; a settled state at about twenty times the intrinsic loss, read with a longer restabilization, has $1.7$ times the total error. The ground-state readings assume an ideal reset by the swap, or a calibrated correction of its residual (Sec.~\ref{sec:ground}). The frontier is not an absolute limit of the state. It depends on the number of readings and, in its cell-error form, on the chosen target; it applies to a displacement that is constant over the block and to measurements of position on independently prepared copies. For other measurements only weaker quantum bounds are available.

The signal is modeled as a pulse confined to a slot of assumed duration, and the readout as a state swap at constant rate with a total efficiency of $0.95$, far above the transfer efficiencies reported so far; below an estimated $0.67$ a vacuum probe is the better sensor, and heating by the swap pulse beyond the absorption budget of Table~\ref{tab:devicecard} is not modeled. The restabilization time was compared at five values and not optimized. Finally, the required frequency stability is beyond what has been demonstrated in this device class.

The choice of readout decides what the grid contributes. A readout that left the measured quadrature in the oscillator would need no grid for a displacement that recurs along one quadrature, since the displacement would keep accumulating, whereas the stabilizer erases it in every window. With a swap readout the grid keeps the gain of Sec.~\ref{sec:sx} for a displacement applied once per reading, and not for a force that stays on.

These results are meant for mechanical sensors that aim to combine a protected non-Gaussian state with optical readout \cite{BoseRMP2025}.

\begin{acknowledgments}
The author thanks the Kurdistan Institution for Strategic Studies and Scientific Research (KISSR) for funding this research.

\emph{Use of AI tools.} Claude Fable 5.2 (Anthropic) was used for literature search; for writing, debugging and plotting code behind the reported results. The author directed this work, verified the results, and is responsible for the content.
\end{acknowledgments}

\section*{Data availability}
The simulated states, the analysis and plotting code, the Monte Carlo outputs with their seeds, and the figure scripts with their inputs that support the findings of this article are deposited at Zenodo under the identifier \href{https://doi.org/10.5281/zenodo.25072603}{doi:10.5281/zenodo.25072603}. The record will be made public on publication of the article; during peer review the materials are available to the editors and referees upon request.

\appendix

\section{Window cycle and states}
\label{app:state}

\emph{Model of the window cycle.} Each stage of a window is a Lindblad evolution $\dot\rho = \sum_j \mathcal D[J_j]\rho$ with $\mathcal D[J]\rho = J\rho J^\dagger - \tfrac12\{J^\dagger J, \rho\}$. During the restabilization the two stabilizer jump operators are, as implemented,
\begin{equation}
\begin{aligned}
J_1 &= \sin(k\hat q) + \ii\,\epsilon\,\cos(k\hat q)\,\hat p , \\
J_2 &= \sin(k\hat p) - \ii\,\epsilon\,\cos(k\hat p)\,\hat q ,
\end{aligned}
\label{eq:jumps}
\end{equation}
with $k = \pi/L$, $L = \sqrt{2\pi}$, and $\epsilon = \Delta^2 = 0.09$ \cite{RSG2020,Sellem2026}. The trigonometric functions are computed from the spectral decompositions of $\hat q$ and $\hat p$ in the truncated space, and each product is taken in the order shown. Both operators act with unit rate in a time unit $t_u$. We fix $t_u$ by matching the slowest relaxation rate of the two dissipators, $\lambda_{\rm gap} = 0.0125/t_u$, to the recovery rate $\lambda_{\rm rec} = 0.49\,\gamma_{\rm eng}$ of Table~\ref{tab:devicecard}; for $\gamma_{\rm eng}/2\pi = 20~\mathrm{kHz}$ this gives $t_u = 0.203~\mu\mathrm{s}$. Loss adds the jump operator $\sqrt{\gamma_m}\,\hat a$. During the signal slot and the readout the stabilization is off, and loss and absorption heating are represented together by a symmetric diffusion with jump operators $\sqrt{D/2}\,\hat a$ and $\sqrt{D/2}\,\hat a^\dagger$, whose rate $D$ adds $\sigma_{\rm diff}^2 = 8.7\times10^{-3}$ to the variance over the readout. This value is an effective input of the model. The intrinsic loss and absorption heating at the budgeted rate, applied over the whole readout, would add $9.3\times10^{-3}$ to the variance of a peak, and the larger value would lower $\FC^{\rm op}$ by $1\%$. During the readout the swap adds the jump operator $\sqrt{\Gamma}\,\hat a$ for the pulse duration $t_p = 79.3~\mu\mathrm{s}$, with $\Gamma t_p = 7$ for the effectively complete swap and $\Gamma t_p = 3$ for the $95\%$ swap (Appendix~\ref{app:sensitivity}). The signal displaces the state at the end of the slot, and the record densities are shifted accordingly. In the main text the readout is rounded to $79~\mu\mathrm{s}$ and a grid window to $125~\mu\mathrm{s}$; with the exact pulse duration a block of $88$ grid windows lasts $11.03~\mathrm{ms}$, and the $44$-grid, $41 + 4$, and $40 + 4$ blocks last $5.51$, $5.46$, and $5.33~\mathrm{ms}$. The simulation and analysis code was written with AI assistance (see Acknowledgments). We checked it against analytic results for Gaussian states, by convergence tests, and by repeating Monte Carlo runs with independent seeds. For the comparison in Sec.~\ref{sec:zzb}, we independently recalculated the bounds from the saved operating state and checked the estimator errors with fresh Monte Carlo runs.

\emph{Operating state.} The stages are iterated from the vacuum until the state at the start of the readout repeats, which takes three to five iterations. The computation uses a Fock space truncated at $N = 100$ levels, where the five highest levels hold a population of $1.5\times10^{-7}$. With $N = 120$ levels the occupation, variance, contrast, purity, Fisher information, and minimum adjacent-cell errors of the cycle states, for all restabilization times of Table~\ref{tab:scan} and for both swaps, are reproduced to the four digits computed. For the effectively complete swap ($\Gamma t_p = 7$) the mode holds $0.007$ quanta after the readout, and the state at the start of the next readout is $\sigma_{\rm op}$, with the moments of Eq.~\eqref{eq:card}, a purity of $0.87$, $\FQ = 26.8$, and $\FC^{\rm op} = 11.85$. For the $95\%$ swap ($\Gamma t_p = 3$) the mode holds $0.33$ quanta after the readout, and the state at the start of the next one has $\bar n = 6.60$, $\Var(\hat q) = 7.10$, $\langle\cos L\hat q\rangle = 0.832$, $\FQ = 26.7$, and $\FC^{\rm op} = 11.75$. Left to settle, the stabilized state has $\bar n = 6.80$, $\langle\cos L\hat q\rangle = 0.877$, and $\FC^{\rm op} = 13.38$.

\emph{Dependence between successive readings.} For a complete swap the mode is left in its ground state whatever the outcome, and successive readings are independent. For the $95\%$ swap we simulated blocks as a chain in which each grid reading is drawn from the exact conditional state selected by the previous light outcome, displaced by the part $a\delta$ of the signal that the swap leaves behind and then restabilized. We decoded these blocks with the decoders of Table~\ref{tab:mixed}, which assume independent readings, and simulated each block with and without the dependence from the same random numbers ($2\times10^5$ blocks per schedule). At $\delta = 0$ the dependence changes the mean-squared error by $-0.1\%$. At $\delta = 6.6L$, where the swap leaves the mode displaced by $1.5L$ and the restabilization does not fully erase it, the mean-squared error rises by $0.85(3)\%$ for $88$ grid readings and by at most $0.91\%$ for the mixed blocks with the envelope kept. In both cases the paired changes of the cell errors are within two standard errors of zero. The adjacent-cell minima $e^*$ of Table~\ref{tab:mixed} are computed for independent readings. The chain keeps the dependence on the preceding reading only; a grid reading that follows a ground-state reading is drawn from the unconditional density.

\emph{High-loss comparison.} Here the loss rate during the stabilization is $\kappa = 0.04\,\lambda_{\rm gap} = 2{,}463~\mathrm{s^{-1}}$, $19.6$ times the intrinsic rate, and the sensor state is the steady state of the stabilizer, with $\bar n = 5.94$, $\Var(\hat q) = 6.44$, $\langle\cos L\hat q\rangle = 0.675$, a purity of $0.58$, $\FQ = 20.4$, and $\FC^{\rm op} = 7.96$, so that $\FQ\,\Var(\hat q)^{-1} = 3.17$, against $3.77$ for $\sigma_{\rm op}$. The restabilization lasts $65~\mu\mathrm{s}$, so $76$ readings fill $11.02$~ms. The full-record decoder then has a cell error of $1.27(4)\times10^{-5}$ and a mean-squared error of $1.76$, against $1.02$ at the intrinsic loss rate, and the gain in Fisher information over a vacuum probe at equal time is $2.4$ for a complete swap and $1.4$ for the $95\%$ swap. With $74$ grid and $2$ ground-state windows, the decoder that keeps the envelope reaches $1.72$, and the one that discards it has a cell error of $1.6\%$. The conclusions of the main text thus hold at the higher loss. The mean-squared error is $1.7$ times that of the operating schedule, a comparison that changes both the loss and the schedule; at the same restabilization time of $65~\mu$s the ratio is $1.27$.

\emph{State at $\Delta = 0.20$.} With the stabilizer set to $\Delta = 0.20$ at the drive strength of the operating state and the intrinsic loss rate, the settled state has $\bar n = 13.93$, $\Var(\hat q) = 14.43$, $\langle\cos L\hat q\rangle = 0.760$, a purity of $0.64$, $\FQ = 49.8$, and $\FC^{\rm op} = 12.71$ ($N = 180$ levels; population of the five highest levels $2\times10^{-6}$). Rebuilt from the ground state, it regains $46\%$ of this Fisher information after $65~\mu\mathrm{s}$ and $96\%$ after $300~\mu\mathrm{s}$, so that in $11$~ms a block carries at most $478$, against $1043$ for the operating schedule.

\section{Decoder}
\label{app:decoder}

\emph{Construction.} The record density $P_{\rm rec}$ is tabulated from the simulated state on a grid of $1253$ points per period over $\pm14$ periods and convolved with the record noise. The first stage maximizes the log-likelihood built from $P_{\rm rec}$ folded onto one period, in which the dependence on the cell cancels. It starts from the circular mean $\arg\sum_i \ee^{\ii 2\pi m_i/L}$ and is refined by eight scoring steps and three Newton steps. The second stage evaluates the full log-likelihood at this position in seven adjacent cells, selects the largest, and refines the estimate by one Newton step of the full likelihood. With ground-state readings in the block, their Gaussian log-likelihood is added in the second stage [Eq.~\eqref{eq:loglik-ground}]. The decoder that discards the envelope keeps the first stage and selects the cell nearest to the mean of the ground-state readings.

\emph{Checks.} (i) For the operating state the error within the correct cell is $1.00$ times the Cram\'er--Rao value, and $1.00$ to $1.01$ times that value for the mixed blocks of Table~\ref{tab:mixed}. (ii) The cell errors agree with the sample-mean expression $2Q[(L/2)/\sigma_{\bar m}]$ to within $15\%$ wherever more than a hundred wrong cells were counted. (iii) The seven candidate cells suffice: at the operating state the standard deviation of the sample mean is $0.11L$, so that the outermost candidates lie $26$ standard deviations away.

\emph{Rare events.} For blocks of grid readings alone the cell error is obtained by counting wrong cells ($50$ in $5\times10^6$ blocks at the operating point). For mixed blocks the grid readings are sampled and the mean of the ground-state readings is integrated on a Gaussian grid, so every block contributes its probability of a wrong cell. This probability is appreciable only for the rare blocks whose grid record is itself ambiguous. With $2\times10^5$ blocks, as used for $n_0 \ge 3$ in Table~\ref{tab:mixed}, the estimates therefore scatter between $0.5$ and $4$ times the exact minimum $e^*$, and we regard them as order-of-magnitude estimates.

\emph{Rotated grid.} In a block of $24$ readings ($3.0$~ms), half of them rotated, the decoder assigns the wrong cell in $3.6\times10^{-4}$ of the blocks, $57$ times less often than with $24$ ordinary grid readings, and the hardest binary separation in a scan from $0.5L$ to $13.2L$ is $0.85L$. A pair closer than one period does not enter the test of Appendix~\ref{app:bounds}, and the factor $57$ comes from the decoder simulations. With $44$ readings no wrong decision occurred in $1.2\times10^5$ blocks ($95\%$ upper limit $2.5\times10^{-5}$). With the $95\%$ swap, $15$ grid readings and $14$ references reach a total error of $2.5\times10^{-3}$ in the same $3.0$~ms, about half that of the rotated block.

\section{Sensitivity in physical units}
\label{app:sensitivity}

All spectral densities are one-sided. Position is $x = \sqrt2\,x_{\rm zp}\,q$ with $x_{\rm zp} = \sqrt{\hbar/2m_{\rm eff}\omega_m} = 3.46~\mathrm{fm}$ for $m_{\rm eff} = 140~\mathrm{fg}$ at $\omega_m/2\pi = 5~\mathrm{GHz}$.

\emph{Displacement.} One block gives $\Var(\hat\delta) = 1/(\nu\FC^{\rm op})$, i.e., $\sigma_\delta = [88\times11.85]^{-1/2} = 0.031$. Referred to the bandwidth of the block,
\begin{equation}
S_x^{1/2} = \sqrt2\,x_{\rm zp}\,\sigma_\delta\sqrt{2T_{\rm block}} \approx 22~\mathrm{am}/\sqrt{\mathrm{Hz}} ,
\end{equation}
for a displacement that is applied once per window, before the swap pulse. This is the local value from the Cram\'er--Rao bound of the record; including the cell errors gives $23~\mathrm{am}/\sqrt{\mathrm{Hz}}$. The standard quantum limit at the same detection noise replaces $\FC^{\rm op}$ by $1/(0.5 + \sigma_{\rm rec}^2) = 1.87$, which gives the ratio $6.3$ quoted in the text. At equal time, $137$ consecutive readings of a vacuum probe carry a Fisher information of $256$ for a complete swap and of $419$ for $\eta_s = 0.95$, where reading $i$ has the mean $\delta\sum_{j\le i}a^{\,i-j}$ with $a = \sqrt{1-\eta_s}$, against $1043$ for the grid sensor.

\emph{Signal pulse.} A resonant force of root-mean-square value $F$ displaces the co-rotating quadrature at the rate $v = Fx_{\rm zp}/\hbar$, so a displacement $\delta$ delivered in a slot of duration $t_s$ requires $F = \hbar\delta/(x_{\rm zp}t_s)$: $76~\mathrm{fN}$ for $\delta = L$ and $0.50~\mathrm{pN}$ for $\delta = 6.6L$ at $t_s = 1~\mu\mathrm{s}$. The latter is a coherent amplitude of $11.7$, i.e., $137$ quanta.

\emph{Readout pulse.} We model the swap as a transfer at a constant rate $\Gamma$ during the readout interval $t_p$, detected in the temporal mode matched to the initial state, $\propto \ee^{-\Gamma t/2}$ \cite{Hofer2011}. The transfer efficiency is $\eta_s = 1 - \ee^{-\Gamma t_p}$, and the mode keeps the fraction $\ee^{-\Gamma t_p}$ of its energy. We consider $\Gamma t_p = 3$, i.e., $\eta_s = 0.95$ and $\Gamma/2\pi = 6.0~\mathrm{kHz}$, where the whole inefficiency lies in the swap, and $\Gamma t_p = 7$, i.e., $\eta_s = 0.999$ and $14~\mathrm{kHz}$, where the swap is effectively complete, leaving $3\%$ of the amplitude, and the inefficiency is optical loss. These are two examples; the total efficiency alone does not fix the pulse.

\emph{Continuous resonant force.} While the pulse is on, the displacement accumulated so far leaves the mode together with the state, and the record responds as to a displacement
\begin{equation}
\delta_F = g\,v\,t_p , \qquad g = \frac{2\left(1 - \ee^{-\Gamma t_p/2}\right)^2}{\Gamma t_p\,\eta_s} ,
\end{equation}
with $g = 0.42$ for $\Gamma t_p = 3$ and $g = 0.27$ for $\Gamma t_p = 7$; a force that acted only before the pulse would have $g = 1$. The force also acts during the restabilization. There the reservoir holds the peaks on the lattice, and the state does not follow the force as a whole: with the force added to all stages of the window cycle of Appendix~\ref{app:state}, the mean position at the start of a readout is only $0.015\,v\,t_p$, while the distribution is distorted. From the derivative of the record density with respect to $v\,t_p$ we find that the $88$ readings of one block carry a Fisher information $\mathcal F = 217$ about $v\,t_p$ for $\Gamma t_p = 3$ and $96$ for $\Gamma t_p = 7$, i.e., $17\%$ and $28\%$ more than the pulse alone would give. Then
\begin{equation}
S_F^{1/2} = \frac{\hbar}{x_{\rm zp}\,t_p}\sqrt{\frac{2T_{\rm block}}{\mathcal F}} \approx 3.9~\mathrm{aN}/\sqrt{\mathrm{Hz}}
\end{equation}
for $\Gamma t_p = 3$ and $5.8~\mathrm{aN}/\sqrt{\mathrm{Hz}}$ for $\Gamma t_p = 7$. A vacuum probe read by the same $88$ pulses and left free in the gaps keeps the displacement that accumulates between the readings; in the same units its Fisher information is $545$ and $218$, i.e., $2.5$ and $2.3$ times that of the grid sensor, and $308$ and $82$ for $137$ consecutive pulses.

\emph{Frequency offset.} The reservoir is defined in the frame of its drives. With the stabilization off, an offset $\delta f$ between the oscillator and the frame rotates the state at the rate $2\pi\delta f$. Writing $\hat x_\theta \equiv \hat q\cos\theta + \hat p\sin\theta$, the swap pulse reads the state with a weight that decays as $\ee^{-\Gamma t}$, so that the record measures
\begin{equation}
\frac{\Gamma}{\eta_s}\int_0^{t_p}\ee^{-\Gamma t}\,\hat x_{2\pi\delta f\,t}\,dt \simeq \hat x_\varphi , \qquad \varphi = 2\pi\,\delta f\,\langle t\rangle ,
\end{equation}
with $\langle t\rangle = 1/\Gamma - t_p\,\ee^{-\Gamma t_p}/\eta_s$, i.e., $0.28\,t_p$ for $\Gamma t_p = 3$ and $0.14\,t_p$ for $\Gamma t_p = 7$. To find the tolerance, we add the Hamiltonian $2\pi\,\delta f\,\hat a^\dagger\hat a$, written in the frame of the drives, to the whole window cycle and iterate until it repeats, so that the rotation that survives the restabilization is included. The Fisher information of one reading in this cycle falls by $3\%$ at $\delta f = 108~\mathrm{Hz}$ for $\Gamma t_p = 3$ and at $193~\mathrm{Hz}$ for $\Gamma t_p = 7$, which corresponds to $\varphi \approx 0.015$ and $0.014~\mathrm{rad}$. For quasi-static Gaussian detuning the root-mean-square width and the free-induction coherence time are related by $\delta f_{\rm rms} = 1/(\sqrt2\,\pi T_2^*)$, which gives the scales of $2.1$ and $1.2~\mathrm{ms}$.

\begin{table*}[t]
\caption{Further blocks of grid and ground-state windows. Columns as in Table~\ref{tab:mixed}; for the blocks shared between two quadratures all entries are per quadrature. The entries for $\Delta = 0.20$ use readings of the settled state. The upper part is for a complete swap; the last four rows are for the $95\%$ swap with the decoder of Appendix~\ref{app:ground} ($5\times10^5$ blocks; upper limits at $95\%$ confidence).}
\label{tab:ground}
\begin{ruledtabular}
\scriptsize
\begin{tabular}{llcccccc}
 & & & \multicolumn{3}{c}{Envelope kept} & \multicolumn{2}{c}{Envelope discarded} \\
Case & $n_g + n_0$ & $T$ [ms] & $e^*$ & $P_{\rm cell}$ & MSE [$10^{-3}$] & $P_{\rm cell}$ & MSE [$10^{-3}$] \\
\hline
Restabilization $65~\mu$s & $76 + 0$ & $11.02$ & $2.3\times10^{-5}$ & $5.9~(4.5$--$7.6)\times10^{-5}$ & $1.39(5)$ & --- & --- \\
 & $74 + 2$ & $10.89$ & $1.3\times10^{-6}$ & $1.7(3)\times10^{-6}$ & $1.057(4)$ & $1.6\times10^{-2}$ & $98$ \\
 & $74 + 3$ & $10.97$ & $2.9\times10^{-7}$ & $3.9(7)\times10^{-7}$ & $1.046(3)$ & $3.1\times10^{-3}$ & $20$ \\
 & $73 + 5$ & $10.99$ & $1.6\times10^{-8}$ & $5(1)\times10^{-8}$ & $1.058(3)$ & $1.4\times10^{-4}$ & $1.91$ \\
 & $72 + 7$ & $11.00$ & $8.5\times10^{-10}$ & $1.6(3)\times10^{-9}$ & $1.070(3)$ & $6.8\times10^{-6}$ & $1.116(3)$ \\
Operating point, two quadratures & $44 + 0$ & $5.50$ & $8.5\times10^{-4}$ & $1.69~(1.61$--$1.78)\times10^{-3}$ & $12.5(3)$ & --- & --- \\
 & $43 + 1$ & $5.46$ & $2.0\times10^{-4}$ & $3.9(2)\times10^{-4}$ & $4.4(1)$ & $8.7\times10^{-2}$ & $546$ \\
 & $42 + 2$ & $5.41$ & $4.7\times10^{-5}$ & $1.02(5)\times10^{-4}$ & $2.62(3)$ & $1.6\times10^{-2}$ & $100$ \\
 & $42 + 3$ & $5.49$ & $9.9\times10^{-6}$ & $2.2(1)\times10^{-5}$ & $2.14(1)$ & $3.2\times10^{-3}$ & $21$ \\
 & $41 + 4$ & $5.45$ & $2.4\times10^{-6}$ & $5.7(2)\times10^{-6}$ & $2.08(1)$ & $6.7\times10^{-4}$ & $6.2$ \\
Settled state, $\Delta = 0.20$ & $88 + 0$ & $42.2$ & $7.5\times10^{-4}$ & $1.54~(1.38$--$1.73)\times10^{-3}$ & $10.5(6)$ & --- & --- \\
 & $87 + 1$ & $41.8$ & $1.6\times10^{-4}$ & $3.3(2)\times10^{-4}$ & $2.9(1)$ & $8.7\times10^{-2}$ & $545$ \\
 & $86 + 2$ & $41.4$ & $3.7\times10^{-5}$ & $7.8(4)\times10^{-5}$ & $1.40(2)$ & $1.6\times10^{-2}$ & $98$ \\
 & $85 + 3$ & $41.0$ & $8.3\times10^{-6}$ & $1.71(9)\times10^{-5}$ & $1.035(6)$ & $3.1\times10^{-3}$ & $20.1$ \\
 & $84 + 4$ & $40.6$ & $1.9\times10^{-6}$ & $3.8(2)\times10^{-6}$ & $0.959(3)$ & $6.4\times10^{-4}$ & $4.9$ \\
\hline
$95\%$ swap, restabilization $65~\mu$s & $74 + 2$ & $10.89$ & $3.8\times10^{-7}$ & $< 7\times10^{-6}$ & $1.019(2)$ & & \\
 & $74 + 3$ & $10.97$ & $4.5\times10^{-8}$ & $< 7\times10^{-6}$ & $1.000(2)$ & & \\
$95\%$ swap, operating point, two quadratures & $42 + 2$ & $5.41$ & $1.5\times10^{-5}$ & $4.2~(2.6$--$6.4)\times10^{-5}$ & $2.17(6)$ & & \\
 & $42 + 3$ & $5.49$ & $1.9\times10^{-6}$ & $8~(2$--$21)\times10^{-6}$ & $1.90(2)$ & & \\
\end{tabular}
\end{ruledtabular}
\end{table*}

\section{Holevo bound for two parameters}
\label{app:holevo}

The modular observables $\cos(L\hat q)$ and $\cos(L\hat p)$ commute, and the grid state supports the simultaneous estimation of both displacements \cite{Duivenvoorden2017,Labarca2026}. For $\sigma_{\rm op}$, however, the symmetric logarithmic derivatives $L_1$ and $L_2$ of the two parameters do not commute on average, $|\mathrm{Im}\,\Tr[\rho L_1L_2]| = 1.96$, so the bound built on them cannot be attained and the relevant limit is the Holevo bound $C^H$ \cite{Holevo2011,AFD2019}, a local, asymptotic bound on the trace of the covariance matrix scaled by the number of copies. For the sum of the two variances we find
\begin{equation}
  \underbrace{0.07457}_{C^{\rm SLD}} \;\le\; \underbrace{0.07467}_{C^{H}} \;\ll\; \underbrace{0.338}_{C^{\rm actual}},
  \label{eq:sandwich}
\end{equation}
where $C^{\rm SLD}$ is the bound from the symmetric logarithmic derivatives and $C^{\rm actual} = 4/\FC^{\rm op}$ is the value achieved when the homodyne readings are split between the quadratures. The fundamental penalty for estimating both quadratures at once is thus $0.14\%$, and the remaining factor $4.5$ is a property of the homodyne readout. Note that $C^H$ is the limit for collective measurements on many copies; for measurements on single copies the Nagaoka bound is at least as tight \cite{Nagaoka1989,Suzuki2016}. A related analysis of attainability for Gaussian sensors is given in Ref.~\cite{Ding2026}.

We compute $C^H$ from its reduction, for two parameters and the sum of the variances, to a concave maximization in one variable. The solver reproduces the known values for the vacuum and for displaced thermal states.

\section{Discrimination of adjacent cells}
\label{app:bounds}

The bounds of this appendix assume windows that act on independently prepared copies of the same state. They constrain any processing of the homodyne record and, in the form given below for exact readings, any measurement of position. They do not constrain measurements of other observables.

\emph{Reduction.} Take two displacements $\delta$ and $\delta + L$ within the span, and a decoder whose cell error, $\Pr(|\hat\delta - \delta| \ge L/2)$, is at most $\varepsilon$ at every displacement. Decide for $\delta$ when $|\hat\delta - \delta| < L/2$ and for $\delta + L$ otherwise. Under the first hypothesis the binary error is the cell error of the decoder. Under the second, deciding for $\delta$ implies $|\hat\delta - \delta - L| > L/2$, a cell error. The average error with equal priors is therefore at most $\varepsilon$. Thus, if the minimum error $e^*_\nu$ for discriminating $\prod_iP_{\rm rec}(m_i - \delta)$ from $\prod_iP_{\rm rec}(m_i - \delta - L)$ exceeds $\varepsilon$, no decoder meets the budget. Passing this test is necessary for a decoder, not sufficient. The argument does not require adjacent cells to be the hardest pair; for $88$ readings of the operating state the minimum error for a separation $2L$ is below $10^{-13}$, far below that for $L$.

\emph{Exact readings of position.} Let each window act on an independently prepared copy of the same state, and let the effect of each complete record $y$ of a window, referred to the state just after the displacement, be a function of $\hat q$, $E_y = f(y|\hat q)$. The distribution of the record is then $\int P(x - \delta)f(y|x)\,dx$, that of a reading $x$ of $\hat q$ followed by the random map $f(y|x)$, which does not depend on $\delta$. The condition concerns the complete record and not each step: a step whose effect is the identity but which rotates the state, followed by a position measurement, measures $\hat p$. It holds for a sequence of steps whose Kraus operators are functions of $\hat q$ with no other dynamics between them, also when a later step is chosen according to earlier outcomes, since products of such operators are again functions of $\hat q$. Identical marginal states alone would not make the windows independent; the independent preparation does. In the model of Sec.~\ref{sec:timing} the homodyne record with its noise is of this form, and so are ancilla rounds that apply the pair $K_\pm^{(\phi)} = \tfrac12[\mathbb 1 \pm \ee^{\ii(u_c\hat q + \phi)}]$ at a wave number $u_c$ and phase $\phi$, the optical analogue of the circuit implementations of Refs.~\cite{Weigand2020,Turcotte2026}, also with a readout visibility below one. Applying the reduction above to $P$ in place of $P_{\rm rec}$, the minimum error $e^{q}_\nu$ for discriminating $\prod_iP(x_i - \delta)$ from $\prod_iP(x_i - \delta - L)$ bounds the cell error of all of them. We find $e^{q}_{88} = 4.2\times10^{-6}$ and $e^{q}_{44} = 8.2\times10^{-4}$ for $\sigma_{\rm op}$, and $e^{q}_{88} = 6.9\times10^{-4}$ for the state at $\Delta = 0.20$, against $4.6\times10^{-6}$, $8.5\times10^{-4}$, and $7.5\times10^{-4}$ with the record noise. For pure grid states $e^{q}_\nu = \varepsilon$ at $\Delta = 0.1938$ for $\nu = 88$ and at $\Delta = 0.2742$ for $\nu = 44$, against $0.1939$ and $0.2744$ with the record noise ($N = 160$).

\emph{Quantum bounds.} Let $\rho_L = \ee^{-\ii L\hat p}\rho\,\ee^{\ii L\hat p}$ be the displaced copy of the state $\rho$. The minimum error $p^*_\nu$ for discriminating $\nu$ copies of $\rho$ from $\nu$ copies of $\rho_L$ by an unrestricted measurement, with equal priors, obeys $\tfrac12[1 - (1 - F^\nu)^{1/2}] \le p^*_\nu \le \tfrac12 Q^\nu$, where $F$ is the fidelity of the two states and $Q = \min_s\Tr[\rho^s\rho_L^{1-s}]$ \cite{FuchsGraaf1999,Audenaert2007}. For $\sigma_{\rm op}$ we find $Q = 0.826$ and $F = 0.795$, so that $1.1\times10^{-5} \le p^*_{44} \le 1.1\times10^{-4}$; for the state at $\Delta = 0.20$, $Q = 0.915$ and $F = 0.885$, so that $5.4\times10^{-6} \le p^*_{88} \le 2.0\times10^{-4}$. In both cases the upper bound lies below $\varepsilon$ while $e^{q}_\nu$ lies above it, so the test on adjacent cells does not exclude a measurement outside the class. Nor does it show that such a measurement identifies the cell: the test is necessary and not sufficient, and we have not constructed a measurement that approaches the bound.

\emph{Role of the envelope.} For a comb multiplied by an envelope, a shift by $L$ realigns the comb, which then cancels from the likelihood ratio. If the envelope is Gaussian, the log-likelihood ratio is linear in the outcome, and the sample mean is the optimal discriminator of the cell. For the simulated states, whose record densities do not factorize in this way, the dominance of the envelope is a numerical result: the Chernoff information of the two shifted densities for one reading exceeds the exponent for a Gaussian of the same variance, $E_{\rm SM} = L^2/\{8[\Var(\hat q) + \sigma_{\rm rec}^2]\}$, by $1.9\%$ for $\sigma_{\rm op}$, $4.4\%$ for the high-loss state, $5.5\%$ for the state at $\Delta = 0.20$, and at most $2.4\%$ for pure grid states with $\Delta \in [0.15, 0.35]$.

\emph{Computation.} We tabulate the distribution of the log-likelihood ratio for one reading and convolve it $\nu$ times; blocks that mix two kinds of reading combine their distributions in the same way. For the Ziv--Zakai bound, Eq.~\eqref{eq:zzb}, we evaluate $P_{\min}(h)$ for separations of spacing $0.005$ up to $h = 3.2L$, with $h = L$ included and a spacing of $0.0005$ below $h = 0.3$, on a position grid of spacing $0.004$ and a log-likelihood bin of $0.002$; cutting the integral at $3.2L$ only lowers the bound. The valley-filled probability factor $\mathcal V(h)$ does not increase with $h$, so on each interval $h\,\mathcal V(h) \ge h_k\,\mathcal V(h_{k+1})$, and the sum $\sum_k h_k\,\mathcal V(h_{k+1})(h_{k+1} - h_k)$ is a lower bound on the integral over separations. The guarantee concerns this integration and takes the computed binary error probabilities as given. For $44$ exact readings it gives $3.427$, against a trapezoidal value of $3.448$; for the homodyne record $4.556$ against $4.583$ with $44$ readings, and $0.962$ against $0.974$ with $88$. We quote the lower sums, rounded down; an independent calculation with finer bins agrees with the trapezoidal values to $0.1\%$.

\section{Ground-state windows}
\label{app:ground}

\emph{Complete swap.} A block consists of $n_g$ grid windows with outcomes $m_i$ and $n_0$ ground-state windows with outcomes $v_j$. Its log-likelihood is
\begin{equation}
\ell(d) = \sum_{i=1}^{n_g}\ln P_{\rm rec}(m_i - d) - \sum_{j=1}^{n_0}\frac{(v_j - d)^2}{2s_0^2} ,
\label{eq:loglik-ground}
\end{equation}
with $s_0^2 = \tfrac12 + \sigma_{\rm rec}^2$. The decoders are those of Appendix~\ref{app:decoder}. Table~\ref{tab:ground} lists the blocks that are quoted in the text and not contained in Table~\ref{tab:mixed}.

\emph{The $95\%$ swap.} Let $Q$ be the position of the mode at the end of a grid window, and let the swap have the efficiency $\eta_s = c^2$, with $a^2 = 1 - c^2$. Referred to its input, the reading is $y = Q + (a/c)v$, where $v$ is the vacuum quadrature of the optical input, of variance $\tfrac12$, and the mode is left with $aQ - cv$. The next reading, taken without restabilization, is $z = aQ - cv + \delta + (a/c)v' + \xi_2$, where $\xi_2$ is the diffusion of its window, of variance $\sigma_{\rm diff}^2$; the diffusion of the first window is part of $Q$. Hence
\begin{equation}
w = z - ay = \delta + \frac{a}{c}\,v' - \frac{v}{c} + \xi_2
\end{equation}
does not contain $Q$: it is Gaussian about $\delta$ with variance $\sigma_{\rm diff}^2 + (1 + a^2)/2c^2 = 0.561$ for $\eta_s = 0.95$. Its noise is correlated with that of $y$, because the light and the mode left behind share $v$. With $b = a/[2c^2\,\Var(w)] = 0.21$, the combination $y + bw$ is independent of $w$; it has the density of the grid record shifted by $(1 + b)\delta$, with the detection variance reduced to $1.6\times10^{-3}$. At fixed displacement the two are independent because the noises are Gaussian; the dependence across pairs is the one tested in Appendix~\ref{app:state}. The same construction applies to a pulse that transfers nearly all of the state: for $\Gamma t_p = 7$, with the remaining inefficiency in the optical detection, $a = 0.030$, and $w$ has the variance $0.5355$, $0.1\%$ above $s_0^2$. A decoder that used $z$ in place of $w$ would bias the reference by $a\delta$, up to $0.2L$ at the edge of the span. The decoder of the envelope-kept columns of Table~\ref{tab:mixed} uses $w$ and $y + bw$ in place of $z$ and $y$, which loses no information; its total error is slightly below that of the complete swap because the noise of the transformed reading is lower. The chain simulation of Appendix~\ref{app:state} uses the simpler decoders of Appendix~\ref{app:decoder} with $w$ as the coarse reading.

\emph{Pairs.} In the blocks of Table~\ref{tab:pairs} every grid window is followed by a ground-state window. A pair then carries the Fisher information $(1+b)^2F' + 1/\Var(w)$, where $F'$ is that of the grid record with the detection variance $1.6\times10^{-3}$; for a complete swap the reference adds $1/s_0^2$ to $\FC^{\rm op}$. At the operating point a pair carries $28.9$ in $205~\mu\mathrm{s}$, against $11.7$ in $125~\mu\mathrm{s}$ for a grid reading alone with the $95\%$ swap. The local estimates of Table~\ref{tab:pairs} are the inverse of these sums over the block. The decoder uses $w$ and $y + bw$ for each pair and the full periodic densities, and is applied to readings simulated with the conditional state of the mode carried from window to window.

\end{document}